\documentclass[10pt,a4paper]{article}
\usepackage[T1]{fontenc}
\usepackage{lmodern,amsmath,amssymb,amsthm,mathtools,microtype,booktabs,array,fancyhdr,placeins,float,enumitem}
\usepackage{url}
\usepackage[hmargin=21mm,top=21mm,bottom=23mm,headheight=13pt,headsep=22pt,footskip=30pt]{geometry}
\usepackage[hidelinks,bookmarksnumbered]{hyperref}
\hypersetup{pdftitle={Common Strictly Positive Real Numerators for Interval Polynomials with an Uncertain Leading Coefficient},pdfkeywords={robust strictly positive real synthesis, interval polynomials, Hurwitz stability, uncertain leading coefficient, counterexample, formal verification}}
\newcommand{\cminus}{9.12531574}
\newcommand{\cplus}{9.12531575}
\newcommand{\re}{\operatorname{Re}}
\newcommand{\RR}{\mathbb R}
\newcommand{\lead}[1]{\par\smallskip\noindent\textbf{#1}\enspace}
\newtheorem{theorem}{Theorem}[section]
\newtheorem{lemma}[theorem]{Lemma}
\newtheorem{proposition}[theorem]{Proposition}
\theoremstyle{definition}
\newtheorem{definition}[theorem]{Definition}
\theoremstyle{remark}
\newtheorem{remark}[theorem]{Remark}
\numberwithin{equation}{section}
\newcommand{\TableBoxRows}{0&$1$&$10^{-30}$\\
1&$1$&$10^{-6}$\\
2&$1$&$1-10^{-12}$\\
3&$9.99998\times10^{-7}$&$1-10^{-12}$\\
4&$9.99996\times10^{-7}$&$10^{-30}$\\
5&$9.99994\times10^{-43}$&$10^{-6}$\\
6&$9.99992\times10^{-87}$&$1-10^{-12}$\\
7&$9.99988997\times10^{-129}$&$1-10^{-12}$\\
8&$9.99985996\times10^{-173}$&$10^{-30}$\\
9&$9.9998\times10^{-245}$&$1/c$\\}
\newcommand{\TableCoverRows}{0&$1.39566\times10^{240}$&$1.2404959\times10^{239}$\\
1&$1.39566\times10^{246}$&$1.24049597\times10^{245}$\\
2&$2.79411\times10^{240}$&$2.48347276\times10^{239}$\\
3&$2.142918\times10^{240}$&$1.9046742\times10^{239}$\\
4&$2.043635\times10^{234}$&$1.816431354\times10^{233}$\\
5&$9.927753469\times10^{202}$&$8.8236744\times10^{201}$\\
6&$9.927727\times10^{160}$&$8.8236577\times10^{159}$\\
7&$1.8864454663\times10^{117}$&$1.38343\times10^{116}$\\
8&$9.91567\times10^{73}$&$3.8132\times10^{73}$\\
9&$1$&$1$\\}
\newcommand{\TableSharpTestRows}{1&3&$9.990013010977659\times10^{-16}$\\
2&1&$10^{83}$\\
3&1&$8.918661115069284\times10^{79}$\\
4&2&$3.749446476320532\times10^{6}$\\
5&3&$3.024543722020932\times10^{116}$\\
6&0&$1.000469214965594\times10^{6}$\\
7&0&$9.999865552415009\times10^{85}$\\
8&1&$9.990019958074197\times10^{-1}$\\
9&1&$7.191767701110065\times10^{82}$\\
10&2&$1.000015997690315\times10^{36}$\\
11&2&$1.001234755288217\times10^{116}$\\}
\newcommand{\TableSharpFeasibleRows}{0&$2.80958798166440753119437427006197699\times10^{-23}$\\
1&$2.80958798166440303686656859127468131\times10^{-17}$\\
2&$5.62479494093483098972917375941371333\times10^{-23}$\\
3&$4.31387921625637557041896079198181946\times10^{-23}$\\
4&$4.11401887073840777687432585157162237\times10^{-29}$\\
5&$1.99846523724845899292296594840068055\times10^{-60}$\\
6&$1.99846175261002873868855586655994703\times10^{-102}$\\
7&$2.99701862532150194867640694313239236\times10^{-146}$\\
8&$10^{-188}$\\
9&$1.99211101337214337707379901625862432\times10^{-262}$\\}
\allowdisplaybreaks[2]
\setlist{leftmargin=*,topsep=4pt,itemsep=2pt}
\begin{document}
\thispagestyle{plain}
\begin{center}
{\Large\bfseries Common Strictly Positive Real Numerators for Interval\\
Polynomials with an Uncertain Leading Coefficient\par}
\medskip
Xin Xin\textsuperscript{1,2,3}\qquad Yanglei Pan\textsuperscript{1}\par
\end{center}
\begingroup\setlength{\footnotesep}{9pt}\renewcommand{\thefootnote}{\arabic{footnote}}%
\footnotetext[1]{School of Automation, Southeast University, Nanjing 210096, China.}%
\footnotetext[2]{Key Laboratory of Measurement and Control of Complex Systems of Engineering, Ministry of Education, Nanjing 210096, China.}%
\footnotetext[3]{Institute of Intelligent Unmanned Systems, Southeast University, Nanjing 210096, China.}%
\renewcommand{\thefootnote}{}%
\endgroup
\begin{abstract}
In an interval model every coefficient of the denominator may be uncertain, including the leading one. We ask whether robust stability of such a coefficient box guarantees one numerator of the same degree that makes every quotient strictly positive real. Synthesis theorems for interval families usually fix the leading coefficient. The general problem contains that case and is symmetric under reversal of the coefficients, but division by the leading coefficient does not reduce it to the monic problem. The answer depends on the order. Xu et al. (arXiv:2612.43486) have recently given the following classification: a common numerator is guaranteed exactly up to order eight, and up to order nine if the leading coefficient is fixed. We give two direct results obtained independently of that work. At order six we construct a common numerator from the seven intervals, extending an earlier monic construction of Xu et al. At order nine existence can fail. Adapting an earlier order-ten example of Xu et al., we give a robustly Hurwitz family in which widening only the leading interval destroys feasibility. The critical ratio of its endpoints lies strictly between $9.12531574$ and $9.12531575$, and at the upper value eleven frequency tests exclude every nonzero numerator of degree at most nine. The existence theorem at order six and the ninth-order counterexample are also verified in Lean~4.
\end{abstract}

\section{The interval problem}\label{sec:box}
Let $\mathcal P$ consist of all real polynomials
\begin{equation}\label{eq:box}
 p(s)=\sum_{j=0}^n a_js^j,\qquad
 0<\ell_j\le a_j\le u_j\quad(0\le j\le n).
\end{equation}
We call $\mathcal P$ a \emph{box} of order $n$. It is \emph{robustly Hurwitz} if every member has all its zeros in the open left half-plane.
We seek one real polynomial $b$ of exact degree $n$ such that
\begin{equation}\label{eq:spr}
 \re\frac{b(i\omega)}{p(i\omega)}>0
 \qquad(p\in\mathcal P,\ \omega\in\RR).
\end{equation}
We call $b$ a common strictly positive real (SPR) numerator. Its leading coefficient is positive by the limit at infinity, so one may make it monic. A \emph{weak numerator} is a nonzero real polynomial of degree at most $n$ satisfying the non-strict inequalities.

\lead{Why the leading coefficient should be free.}
The classical question \cite{dasgupta,anderson} is usually studied for monic denominators. Three observations suggest the box \eqref{eq:box} as the natural setting. First, the leading coefficient of a model is often a product of physical parameters and is then no better known than the others. Secondly, the substitution $s\mapsto1/s$ exchanges $a_0$ and $a_n$ and preserves stability, the box structure and \eqref{eq:spr}. The class \eqref{eq:box} is closed under this symmetry, whereas the monic class is not. Thirdly, the freedom to normalize the numerator does not extend to the denominator box. Dividing each $p$ by $a_n$ couples all the remaining coefficients. For example, for $n\ge2$ the largest possible $a_0/a_n$ and the smallest possible $a_1/a_n$ require opposite choices of $a_n$ when $\ell_n<u_n$. The interval hull of the normalized family can lose stability, and this happens for the ninth-order box $\mathcal P(10^6)$ of Section~\ref{sec:nine} (Remark~\ref{rem:cover}). If $a_0$ or $a_n$ is fixed, scaling and reversal lead back to a monic box. The case left by these two reductions is the one in which both end coefficients vary.

\lead{Earlier results.}
For monic families, existence is known through order four \cite{anderson,four} and was proved by Xu, Yu, Wang and coauthors at orders five, six and seven \cite{quintic,sextic,septic}. In \cite{ten} they also constructed monic counterexamples at every order from ten onwards. The same paper treats robustly Hurwitz boxes in which all coefficients vary, and proves existence at every order if $\ell_j/u_j\le10^{-5}$ for every interior index. While the present article was being prepared for submission, the same group gave the complete order classification \cite{sharp}. A common numerator is guaranteed exactly for $n\le9$ if the leading coefficient is fixed and exactly for $n\le8$ if it varies in a positive interval. The positive part descends from the monic ninth-order theorem, and a Lean~4 formalization accompanies the preprint.

\lead{Results.}
Write $G_n$ for the assertion that every robustly Hurwitz box \eqref{eq:box} of order $n$ admits a common SPR numerator. We prove $G_6$ and disprove $G_9$. Both order statements are contained in the classification of \cite{sharp}. We developed the sextic construction and the ninth-order example independently of \cite{sharp}, and our proofs do not use it. The construction extends the monic one in \cite{sextic}, and the example adapts the endpoint pattern and the finite test of \cite{ten}. These proofs give the following additional information. For order six, \cite{sharp} proves existence by descent from order nine, and its Lean project from monic order seven; we add an explicit construction from the seven intervals. At order nine Xu et al.~\cite[Theorem~2.4]{sharp} give counterexamples with integer endpoints for every set of varying indices containing $\{0,1,4,5,8,9\}$, including the case where all ten coefficients vary. We follow a different family, in which only the leading interval is widened, and enclose the ratio at which feasibility is lost in an interval of length $10^{-8}$. A critical ratio on another path, with fixed marginal intervals after normalization, is shown to exist in \cite[Proposition~C.3]{sharp}.

\begin{theorem}[Order six]\label{six}
Every robustly Hurwitz box of sextics has a common SPR numerator of degree six. One can construct it from the seven intervals by polynomial root calculations, arithmetic and comparisons.
\end{theorem}
\begin{theorem}[Order nine]\label{nine}
Fix the nine intervals $[\ell_j,u_j]$ for $j<9$ and the upper bound $u_9$ as in Table~\ref{tab:box} (page~\pageref{tab:box}). The ninth-order box $\mathcal P(c)$ with these intervals and $a_9\in[u_9/c,\,u_9]$ is robustly Hurwitz for $1\le c\le10^6$. There is a number $c_*$ with
\[
 \cminus<c_*<\cplus
\]
such that a common SPR numerator exists exactly for $c<c_*$ in this range. At $c_*$ the weak numerator is unique up to positive scaling. For $c>c_*$ there is no weak numerator.
\end{theorem}

\lead{Main ideas.}
At each frequency the even and odd parts of the denominators fill a rectangle, and the same four Kharitonov polynomials give its corners at every frequency. A numerator is therefore tested by four polynomial inequalities on the half-line $t=\omega^2\ge0$. At order six we enclose the odd part between two quadratics that share roots with the even extremes. Interpolation at four double contacts gives a candidate numerator. When the two end scales are very different, it can fail in one short frequency interval. A single correction, whose gain is taken from an explicit interval, repairs it there without losing positivity elsewhere. At order nine, the coefficient rows of eleven of these inequalities, taken at selected frequencies, have rank ten and a linear dependence with positive weights. Hence no nonzero polynomial of degree at most nine satisfies all of them. A rational numerator verifies feasibility just below the critical ratio. Uniqueness at the critical ratio follows from an interpolation argument with ten contacts.

\lead{Organization.}
Section~\ref{sec:formulation} fixes the frequency and vertex conventions and collects basic lemmas. Section~\ref{sec:six} gives the construction at order six. Its uniform gain estimates are proved in Appendix~\ref{S:bounds}. Section~\ref{sec:structure} treats boxes at which strict feasibility is lost, for every order $n\ge2$. Section~\ref{sec:nine} gives the ninth-order counterexample, its critical ratio and some refinements. Section~\ref{verify} describes the programs and the formal proofs. Appendices~\ref{app:lemmas}--\ref{app:repro} contain two proofs, a monic polytope that gives equivalent tests, the numerical data and a list of the programs. The arguments for orders six and nine are independent of each other.

\section{Formulation and basic lemmas}\label{sec:formulation}
\subsection{Interval families}
Let $n\ge1$. A polynomial is Hurwitz if all its zeros lie in the open left half-plane. A real rational function is positive real if it is analytic and has nonnegative real part in the open right half-plane. We list coefficients in ascending powers unless a different convention is specified.

In the classical terminology the box \eqref{eq:box} is an interval polynomial (family). Intervals may be degenerate $(\ell_j=u_j)$. The box is \emph{monic} if $\ell_n=u_n=1$. (Positivity of the lower endpoints is no restriction: a Hurwitz polynomial with positive leading coefficient has positive coefficients.) A \emph{face} of $\mathcal P$ is the sub-box obtained by fixing one coefficient at an endpoint of its interval. An interval $[\ell_j,u_j]$ has \emph{even} or \emph{odd parity} according to the parity of $j$.

Write $t=\omega^2$ and split every polynomial into even and odd parts,
\begin{gather*}
 p(i\omega)=E_p(t)+i\omega\,O_p(t),\\
 E_p(t)=\sum_k a_{2k}(-t)^k,\qquad O_p(t)=\sum_k a_{2k+1}(-t)^k .
\end{gather*}
For $t\ge0$ the values $E_p(t)$, $p\in\mathcal P$, fill the interval $[E^-(t),E^+(t)]$, and $O_p(t)$ fills $[O^-(t),O^+(t)]$, where
\begin{equation}\label{eq:khar}
\begin{aligned}
 E^+&=u_0-\ell_2t+u_4t^2-\ell_6t^3+\cdots,\\
 E^-&=\ell_0-u_2t+\ell_4t^2-u_6t^3+\cdots,\\
 O^+&=u_1-\ell_3t+u_5t^2-\ell_7t^3+\cdots,\\
 O^-&=\ell_1-u_3t+\ell_5t^2-u_7t^3+\cdots.
\end{aligned}
\end{equation}
The four \emph{Kharitonov polynomials} of $\mathcal P$ are the members with $(E_p,O_p)=(E^\pm,O^\pm)$. We index them by $0,1,2,3$ for $(E^+,O^+)$, $(E^+,O^-)$, $(E^-,O^+)$, $(E^-,O^-)$ and call them the \emph{vertices} of $\mathcal P$. The box $\mathcal P$ is robustly Hurwitz if and only if its four vertices are Hurwitz (Kharitonov's theorem \cite{kharitonov}, stated there for monic families; for an interval leading coefficient of constant sign see, e.g., \cite{bck}).

\subsection{Common numerators, strict and weak}
\begin{definition}\label{def:num}
A \emph{common SPR numerator} of $\mathcal P$ (a \emph{strict numerator}, for short) is a real polynomial $b$ of exact degree $n$ that satisfies \eqref{eq:spr}. A \emph{weak numerator} of $\mathcal P$ is a nonzero real polynomial $b$ of degree at most $n$ such that $\re\bigl(b(i\omega)/p(i\omega)\bigr)\ge0$ for all $p\in\mathcal P$ and $\omega\in\RR$.
\end{definition}
For a Hurwitz denominator and a numerator of the same degree, \eqref{eq:spr} is the definition of SPR used in \cite[Definition~3]{betser} and \cite[Definition~1]{wangyu}; several inequivalent definitions circulate for other relative degrees, and we do not need them.  The weak notion covers every degree up to $n$, so that an exclusion of all weak numerators excludes every proper ratio $b/p$.
The sign of the real part in \eqref{eq:spr} is the sign of $\re\bigl(b(i\omega)\overline{p(i\omega)}\bigr)$, which is the \emph{pairing}
\begin{equation}\label{eq:pairing}
 H_p(t;b)=E_b(t)E_p(t)+tO_b(t)O_p(t),\qquad t=\omega^2\ge0 .
\end{equation}
It is linear in $b$ and affine in $p$. Thus, for a robustly Hurwitz box $\mathcal P$, a nonzero real polynomial $b$ of degree at most $n$ is a weak numerator if and only if $H_p(t;b)\ge0$ for all $p\in\mathcal P$ and $t\ge0$. Every strict numerator is a weak numerator; a weak numerator need not have degree $n$, and its pairings may vanish at some frequencies.

\emph{$M_n$} is the assertion: every robustly Hurwitz monic box of order $n$ has a common SPR numerator. \emph{$G_n$} is the same assertion for all boxes \eqref{eq:box} of order $n$, as in Section~\ref{sec:box}. Both are universal statements, and degenerate intervals are admitted in both. Multiplying a box by a positive constant changes nothing, so $M_n$ covers every box with a degenerate leading interval, and $G_n\Rightarrow M_n$.

\begin{lemma}[Four vertices; cf.\ {\cite[Theorem~1]{dasgupta}, \cite[Lemma~2.1]{ten}}]\label{lem:vertex}
Let $b$ be a real polynomial of degree at most $n$ and let $t\ge0$. Then $H_p(t;b)>0$ for all $p\in\mathcal P$ if and only if $H_p(t;b)>0$ for the four vertices of $\mathcal P$; the same holds with $\ge$ in place of $>$. In particular, for a robustly Hurwitz box $\mathcal P$, a polynomial of degree $n$ is a common SPR numerator if and only if \eqref{eq:spr} holds for the four vertices, and a nonzero polynomial of degree at most $n$ is a weak numerator if and only if it is one for the four vertices.
\end{lemma}
\begin{proof}
For fixed $t\ge0$ the pairing \eqref{eq:pairing} is affine in the point $(E_p(t),O_p(t))$, which ranges over the rectangle $[E^-(t),E^+(t)]\times[O^-(t),O^+(t)]$. An affine function is positive (nonnegative) on a rectangle if and only if it is so at the four corners. The corners are attained by the same four polynomials for all $t\ge0$, because the signs of the terms in \eqref{eq:khar} do not change on $t\ge0$; this is the whole content of the lemma, and the argument does not use the degree of $b$ or a normalization of the leading coefficient.
\end{proof}

\begin{lemma}[Strict numerators]\label{lem:strict}
Let $b$ be a common SPR numerator of a robustly Hurwitz box $\mathcal P$. Then $b_0>0$ and $b_n>0$; there is $\epsilon_0>0$ with $H_p(t;b)\ge\epsilon_0(1+t)^n$ for all $p\in\mathcal P$, $t\ge0$; $\re(b/p)>0$ in the closed right half-plane for every $p\in\mathcal P$; and $b$ is Hurwitz, so that all its coefficients are positive.
\end{lemma}
\begin{proof}
At $\omega=0$, \eqref{eq:spr} gives $b_0/a_0>0$. Since $\deg b=n$, the limit of $b(i\omega)/p(i\omega)$ as $\omega\to\infty$ is $b_n/a_n\ne0$; it is a limit of numbers with positive real part and is real, so $b_n>0$. The function $H_p(t;b)/(1+t)^n$ is continuous and positive on the compact set $\mathcal P\times[0,\infty]$ (its value at $t=\infty$ is $a_nb_n$), which gives $\epsilon_0$. The function $b/p$ is analytic and bounded in $\re s\ge0$ and continuous on the closed half-plane including the point at infinity; by the minimum principle for the harmonic function $\re(b/p)$, its infimum over the half-plane is attained on the imaginary axis or at infinity and is therefore positive. In particular $b$ has no zero in $\re s\ge0$.
\end{proof}

\pagebreak
\begin{lemma}[Structure of weak numerators]\label{lem:weak}
Let $\mathcal P$ be a robustly Hurwitz box of order $n\ge2$ with a nondegenerate interval in each parity, and let $b$ be a weak numerator of $\mathcal P$. Then
\begin{itemize}
\item[(a)] $\deg b\in\{n-1,n\}$; all zeros of $b$ lie in $\re s<0$, except possibly a simple zero at $s=0$; consequently the leading coefficient of $b$ is positive, all coefficients of $b$ from the lowest nonzero one up to the leading one are positive, and $b_1>0$;
\item[(b)] $E_b$ and $O_b$ have no common root (real or complex).
\end{itemize}
\end{lemma}
The proof is in Appendix~\ref{app:lemmas}. For the monic degree-seven first-loss case of part~(a), see also \cite[Proposition~3.1(i)]{septic}.

\subsection{Finite obstructions}
For a pair $(p,t)$ and a degree bound $d$, let $R(p,t)\in\RR^{d+1}$ be the row with entries
\begin{equation}\label{eq:rows}
 R_{2k}=(-t)^kE_p(t),\qquad R_{2k+1}=t(-t)^kO_p(t),
\end{equation}
so that $R(p,t)\,b=H_p(t;b)$ for every $b$ of degree at most $d$ (identified with its coefficient vector). We call a pair $(p,t)$ with $p\in\mathcal P$ and $t>0$ a \emph{test}; by Lemma~\ref{lem:vertex} tests on the four vertices suffice, but tests on other members are admitted.

\begin{lemma}[Finite obstruction {\cite[Lemma~3.1]{ten}}]\label{lem:finite}
Let $(p_i,t_i)$, $1\le i\le q$, be pairs with $p_i\in\mathcal P$ and $t_i>0$. If the $q\times(d+1)$ matrix with rows $R(p_i,t_i)$ has rank $d+1$ and $\sum_i w_iR(p_i,t_i)=0$ for some weights $w_i>0$, then for every nonzero real $b$ of degree at most $d$ there is an $i$ with $H_{p_i}(t_i;b)<0$.
\end{lemma}
\begin{proof}
The vector $(H_{p_i}(t_i;b))_i$ is nonzero by the rank condition, and its weighted sum with positive weights is zero.
\end{proof}

A set of tests as in Lemma~\ref{lem:finite} with $d=n$ is a certificate that the box has no weak numerator, hence no strict one. Proposition~\ref{prop:min} shows that such a certificate needs at least $n+2$ tests, and that $n+2$ always suffice when no weak numerator exists.

\begin{lemma}[Zero width in one parity]\label{lem:parity}
Let $\mathcal P$ be a robustly Hurwitz box of order $n\ge1$. If all coefficient intervals of even index are degenerate, or all those of odd index are, then $\mathcal P$ has a common SPR numerator.
\end{lemma}
The proof is also in Appendix~\ref{app:lemmas}.

\subsection{Scaling and reversal}\label{sec:polytope}
\begin{lemma}[Reversal]\label{lem:reversal}
For a polynomial $p$ of degree $n$ let $\tilde p(s)=s^np(1/s)$, and for $b$ of degree at most $n$ let $\tilde b(s)=s^nb(1/s)$. The map $p\mapsto\tilde p$ sends a box to a box, with the intervals in reversed order, and preserves the Hurwitz property. A polynomial $b$ is a strict (weak) numerator of $\mathcal P$ if and only if $\tilde b$ is a strict (weak) numerator of $\widetilde{\mathcal P}$.
\end{lemma}
\begin{proof}
The roots of $\tilde p$ are the reciprocals of those of $p$. For $\omega\ne0$, $\tilde b(i\omega)/\tilde p(i\omega)=b(-i/\omega)/p(-i/\omega)$, so the real parts on the imaginary axis are the same up to the change of variable $\omega\mapsto-1/\omega$, and the values at $\omega=0$ and $\omega=\infty$ are exchanged. A strict numerator has $b_0>0$ (Lemma~\ref{lem:strict}), so $\tilde b$ has exact degree $n$.
\end{proof}
A box with a degenerate leading interval is monic after scaling, and by Lemma~\ref{lem:reversal} a box with a degenerate constant interval is monic after reversal and scaling. Division by an \emph{uncertain} leading coefficient, on the other hand, generally couples the lower coefficients. For the normalized image $\mathcal N=\{p/a_n:p\in\mathcal P\}$, the smallest monic box containing it has the intervals
\begin{equation}\label{eq:enclosure}
 \bigl[\ell_j/u_n,\ u_j/\ell_n\bigr],\qquad 0\le j<n,
\end{equation}
whose endpoint ratios are those of $\mathcal P$ multiplied by $u_n/\ell_n$. This enclosure may fail to be robustly Hurwitz although $\mathcal P$ is; then no monic theorem applies to it. Remark~\ref{rem:cover} contains an example. For stability and numerator tests we can instead use a subset of $\mathcal N$, the polytope of Appendix~\ref{app:polytope}.

\FloatBarrier
\section{Direct construction at order six}\label{sec:six}
This section and Appendix~\ref{S:bounds} prove Theorem~\ref{six}. The construction uses only the seven input intervals, polynomial roots, arithmetic and comparisons. The proof uses two finite integer sign checks.

We enclose the odd part by two quadratics that touch the even endpoints at four prescribed frequencies. Interpolation gives a candidate numerator. When the two end scales are very different, the candidate can fail in a short frequency interval. We give a single correction that works there without losing positivity elsewhere. The root coordinates, the two quadratic bounds, the four double contacts and the correction direction below follow the monic construction of Xu et al.\ \cite{sextic}. For $\ell_6=u_6$ our baseline, weights and point $\rho$ coincide with theirs up to normalization. We retain the ratio $r=u_6/\ell_6$ throughout, and we choose the gain of the correction from an explicit interval.

\subsection{Root coordinates and an odd-part enclosure}
If any interval has zero width, enlarge all intervals slightly, retaining positive lower bounds and robust stability. Compactness and openness of the fixed-degree Hurwitz set guarantee success by repeated halving and four vertex tests. Restrict the answer back to the original box. Henceforth all widths are positive.

Divide only the even part by $\ell_6$. Denote the resulting extremes by
\[
 E_-=-r(t-a)(t-b)(t-c),\qquad E_+=-(t-A)(t-B)(t-C).
\]
In this section and Appendix~\ref{S:bounds}, the scalar $b$ is a root, and the numerator is denoted by $\beta$. Keep the odd extremes in their original amplitudes, $O_\pm=q_\pm(t-\sigma_\pm)(t-\tau_\pm)$. By Hermite--Biehler at all four corners \cite{bck}, each even cubic has one root in each of the three intervals separated by either pair of odd roots. Comparing the signs of the ordered extremes within these intervals gives
\[
 0<a<A<\sigma_-<\sigma_+<B<b<\tau_+<\tau_-<c<C.
\]
Write $f=b-B$, $g=c-b$, $\Delta_\pm=\tau_\pm-\sigma_\pm$ and put
\[
 U=(t-A)(t-c),\quad V=(t-B)(t-b),\quad
 h=\frac{q_-\Delta_-}{c-A},\qquad m=\frac{q_+\Delta_+}{hf}.
\]
Then
\begin{equation}\label{eq:oddenclosure}
 hU<O_-\le O_+<hmV\quad(t\ge0),\qquad
 m>1,\quad \frac{c-A}{f+2g}\le m\le\frac{c-A}{f}.
\end{equation}
Indeed, map an outer root interval affinely to $[-1,1]$ and write the inner roots as $d\pm w$, $0<w<1$, $|d|<1-w$. The quadratic $(x-d)^2-w^2-w(x^2-1)$ has positive leading coefficient and discriminant $4w[d^2-(1-w)^2]<0$. Apply this first to $[A,c]$ and the roots of $O_-$, then to the roots of $O_+$ and $[B,b]$. The middle comparison in \eqref{eq:oddenclosure} uses $t\ge0$. The coefficient bounds give $q_+\ge q_-$ and $q_+(\sigma_++\tau_+)\le q_-(\sigma_-+\tau_-)$. Thus $\sigma_+-\sigma_-\le\tau_--\tau_+<g$, so $\Delta_-<\Delta_++2g$. Use $\Delta_+>f$ and $\Delta_-<c-A$ for the two lower bounds. Comparing discriminants gives $q_+\Delta_+\le q_-\Delta_-$.

\subsection{The uncorrected numerator}
For $E=E_\pm$ and $H=U,mV$ set $Q=FE+tGH$. The physical odd value $O_p/h$ lies strictly between the two choices of $H$. Start with
\begin{align}
 G_0&=U+mV,\nonumber\\
 F_0&=m\left[\frac{(t-b)(t-c)(AB-Ct)}{(C-A)(C-B)}
       +\frac{(t-A)(t-B)(bc-at)}{r(b-a)(c-a)}\right].\label{eq:fbase}
\end{align}
At the nodes $z=(A,B,b,c)$ use respectively the pairs
\[
 (E_+,U),\quad(E_+,mV),\quad(E_-,mV),\quad(E_-,U).
\]
For each pair, substitution gives $Q_0(z_i)=Q'_0(z_i)=0$. Write $P_{E,H}=Q_0/(t-z_i)^2$. Direct division gives
\begin{align*}
 R(t)&=\frac{a(t-A)(t-B)}{(b-a)(c-a)}
      +\frac{r(t-a)(Ct-AB)}{(C-A)(C-B)},\\
 P_{-,U}&=t(t-A)^2+m(t-b)^2R(t),\\
 P_{-,mV}&=m[(t-c)^2R(t)+mt(t-B)^2].
\end{align*}
The independent intervals make every coefficient of $W=E_+-E_-$ positive. In particular $W'(a)>0$ gives
\[
 r(b-a)(c-a)>(C-a)(A+B-2a)+(A-a)(B-a)>(C-A)(B-A).
\]
For $A<t<B$, use $Ct-AB\ge A(C-B)$ and $t-a>t-A$ to dominate the negative first summand of $R$. Elsewhere both summands are nonnegative except possibly between $a$ and $AB/C$.

For clarity, reversing a polynomial of order $n$ means replacing it by $s^np(1/s)$. Reversing numerator and denominator preserves strict positivity by real conjugation and exchange of zero and infinity. In order six the new roots in increasing order are $(1/C,1/c,1/b,1/B,1/A,1/a)$, and
\[
 r'=\frac{ABC}{rabc},\quad m'=\frac{mBb}{Ac},\quad
 G'_0(t)=\frac{t^2G_0(1/t)}{Ac},\qquad
 F'_0(t)=-\frac{rabc\,t^3F_0(1/t)}{(Ac)^2}.
\]
Here primes denote reversed data. The even extremes exchange roles, so the upper-even exception is between $C$ and $bc/a$. At $0<t\le a$ both even extremes are nonnegative and $G_0>0$. If $F_0<0$, use $E_+$, which is safe there. The analogous argument after reversal covers $t\ge C$. Thus if $AB\le aC\le bc$ the baseline suffices. If $aC>bc$, reverse first. In the remaining orientation $aC<AB$ the only adverse interval is $a<t<AB/C$, where $G_0>0$ and only $(E_-,U)$ needs repair.

\subsection{A direction preserving all four contacts}
Write $\pi(t)=\prod_i(t-z_i)$ and $w_i=-E_i'(z_i)/(H_i'(z_i)\pi'(z_i))$, so that
\[
 w=\left(\frac{C-A}{(b-A)(c-A)^2},\frac{C-B}{mf^2(c-B)},
 \frac{r(b-a)}{m(b-A)f^2},\frac{r(c-a)}{(c-A)^2(c-B)}\right).
\]
Set $\Omega=\sum w_i$, $\rho=\sum w_i z_i/\Omega$, $X=\Omega(\rho-B)(b-\rho)$, and
\begin{align}
 F_1=t(t-\rho),\qquad G_1&=\sum_i w_i(z_i-\rho)\prod_{j\ne i}(t-z_j),\label{eq:directdir}\\
 F=F_0+\lambda F_1,\qquad G&=G_0+\lambda G_1,\qquad\lambda\ge0.\nonumber
\end{align}
The cubic term of $G_1$ vanishes. Interpolation gives $G_1(z_i)=-(z_i-\rho)E_i'(z_i)/H_i'(z_i)$, so the full pairing is $(t-z_i)^2(P_{E,H}+\lambda t S_{E,H})$, where
\[
 S_{E,H}=\frac{(t-\rho)E+G_1H}{(t-z_i)^2}.
\]
All removable quotients are evaluated by polynomial division. Appendix~\ref{S:bounds} proves
\begin{equation}\label{eq:innerbound}
 B<\rho<b,\qquad S_{-,mV}>0,\quad S_{+,mV}>0\quad(t>0).
\end{equation}
In particular $G_1$ has signs $+,-,-,+$ at the nodes and roots in $(A,B)$ and $(b,c)$. It reinforces the signs of $G_0$ outside those two gaps.

\subsection{Computing the allowable correction}
After choosing the orientation, including in the balanced case, replace $p(s)$ by $p(\sqrt{A_{\rm old}}\,s)$ and recompute all data, so $A=1$. Define
\begin{align*}
 V_a&=\frac{(C-1)(B-1)+r(c-a)(c-b)}{(c-1)^2},\\
 H_R&=r-V_a,\quad K_R=\frac{r(1-a)(b-1)}{c-1},\qquad
 H_L=1-V_a,\quad K_L=\frac{(C-c)(c-B)}{c-1},\\
 U_R(z,y)&=(1-(z-1)y)(H_R+K_Ry),\qquad
 U_L(z,y)=(1-(c-z)y)(H_L+K_Ly).
\end{align*}
From $\sum_iw_i(z_i-\rho)^2=X+V_a$ (expand $\sum_iw_i(z_i-B)(z_i-b)$) and \eqref{eq:directdir},
\[
 \frac{S_{-,U}}{(t-1)^2}=X-U_R(\rho,1/(t-1)),\qquad
 \frac{S_{+,U}}{(t-c)^2}=X-U_L(\rho,1/(c-t)).
\]
On $t\ge b$ we have $P_{-,U}\ge t(t-1)^2$ and on $0\le t\le B$ we have $P_{+,U}\ge t(t-c)^2$ by reversal. Thus these two quadratics control the allowable upper bound on $\lambda$.

To compute the lower bound use the change of coordinates $p_*=1-a$, $z'=(z-a)/p_*$ for every root and $t'=(t-a)/p_*$. The translated width $W(a+p_*t')/p_*^3$ has positive coefficients. Keep $r,m$ unchanged. Then $w'_i=p_*^2w_i$, $\rho'=(\rho-a)/p_*$, $X'=X$, $H'_i=H_i$ and $K'_i=K_i/p_*$ for $i=L,R$. The reciprocal coordinate is $y'=p_*y$, leaving both upper tests invariant, even for $0<t<a$ where the translated coordinate is negative. We use this solely as a change of variables in polynomial inequalities.

In the following display use the translated data, omitting primes, so $a=0$. Set $x=B/C$, $K=K_R$, $D_0=K_R-H_R$, and define
\begin{align}
 T&=\frac{mrBb^2}{(C-1)(C-B)},\qquad
 P(t)=(1-t)^2-T(1-t/b)^2(1-t/x),\nonumber\\
 S(t)&=X(1-t)^2+(\rho-t)[Kt+D_0(1-t)],\qquad
 L_*=\frac{(T-1)_+}{X+\rho D_0},\label{eq:gain}\\
 D_*&=\max\left\{0,\max_{0\le y\le1/(b-1)}[U_R(\rho,y)-X],
 \max_{0\le y\le1/(c-B)}[U_L(\rho,y)-X]\right\}.\nonumber
\end{align}
Here $v_+=\max(v,0)$. Appendix~\ref{S:bounds} shows that $S>0$ on $[0,x]$, that the maximum of $(-P/S)_+$ there is $L_*$ and that $L_*D_*<1$. Compute these quantities with the actual translated gains. Each quadratic maximum needs only the two endpoints and a possible interior vertex. Use
\begin{equation}\label{eq:choose}
 \lambda=\begin{cases}(L_*+1/D_*)/2&D_*>0,\\ L_*+1&D_*=0.\end{cases}
\end{equation}
This choice applies to the adverse orientation. In the balanced case take $\lambda=0$.

\subsection{Transfer and recovery of strict positivity}
Restore primes on the translated data. Direct substitution yields $S_{-,U}(t)=p_*^2 S'(t')$ and, on $a\le t\le B/C$,
\[
 \frac{P_{-,U}(t)}{t}-p_*^2P'(t')
 =\frac{m(b-t)^2a(1-t)(B-t)}{t}
 \left[\frac{1}{(b-a)(c-a)}+\frac{r}{(C-1)(C-B)}\right]\ge0 .
\]
Here $0\le t'\le B'/C'$ follows from
$p_*(B-a)-(C-a)(t-a)=(1-a/t)(B-Ct)+a(1-t)(B/t-1)$. Hence the very same $\lambda$ works in the original coordinates. For $B/C<t<1$, the lower-even correction with $U$ is positive by $S'(t')>0$ for $0\le t'<1$ from its formula, and the baseline is already positive.

For completeness, the following interval check accounts for every other bound. On $0<t<1$, $G>0$. If $F<0$ use the left test with $E_+,U$, whose extended interval includes $p_* /(c-t)$ for $t<a$. If $F\ge0$ the result is immediate up to $a$ and the preceding lower-even comparison applies thereafter. On $[1,B]$, $F<0$ by \eqref{eq:fbase} and \eqref{eq:directdir}, so use $E_+$ with the left test and \eqref{eq:innerbound}. On $[B,b]$, $G<0$, so only $mV$ is needed. On $[b,c]$, $F>0$, so use $E_-$ with the right test and \eqref{eq:innerbound}. Above $c$, $G>0$. If $F\ge0$ use the right test. If $F<0$ and $t\ge C$, both terms have the correct sign. For $c<t<C$ the $E_+,U$ baseline is positive and so is its correction because $E_+,U,F_1,G_1>0$ there.

At the four contacts the sign of $G$ is $+,-,-,+$ and replacing the active auxiliary odd endpoint by the physical value increases the pairing strictly by $tG(O_p/h-H_i)$. At the ends,
\[
 \begin{aligned}F(0)&=mBbc\left(\frac1{(C-1)(C-B)}+\frac1{r(b-a)(c-a)}\right)>0,\\
 -[t^3]F&=m\left(\frac C{(C-1)(C-B)}+\frac a{r(b-a)(c-a)}\right)>0 .\end{aligned}
\]
In current units the numerator is
\begin{equation}\label{eq:sexticoutput}
 \boxed{\displaystyle \beta(s)=\frac h{\ell_6}F(-s^2)+sG(-s^2).}
\end{equation}
Its physical pairing is $h$ times the normalized pairing. Substitute $s/\sqrt{A_{\rm old}}$ for $s$ and reverse the result if the input was reversed. Positive constant and leading coefficients preserve exact degree and positive feedthrough. This proves Theorem~\ref{six}, subject to the uniform estimates proved in Appendix~\ref{S:bounds}. \hfill\qedsymbol

\subsection{Worked example with a positive correction demand}
For a test of the nontrivial branch, take the following endpoints in ascending powers:
\begin{align*}
 \ell&=(963/2500,\ 54,\ 384,\ 1003/40,\ 4494107/10^5,\ 81/80,\ 1),\\
 u&=(340,\ 102,\ 19262247/50000,\ 1161/40,\ 45,\ 83/80,\ 107/100).
\end{align*}
All four Routh tests pass. The roots are
$(a,A,B,b,c,C)=(0.001,1,10,12,30,34)$, so $aC=0.034<B$.
The odd endpoints give $m\simeq8.3218814$.
In translated coordinates \eqref{eq:gain} gives $L_*\simeq3.6068224$ and $D_*=0$.
Using \eqref{eq:choose}, normalizing at zero and rounding gives
\[
 \beta(s)=1+16.177s+2.3288s^2+3.3112s^3+0.23783s^4+0.14530s^5+0.0030903s^6 .
\]
The four rational pairings of this rounded polynomial are certified positive by Bernstein subdivision with $5,6,5,6$ leaves. The positive demand refers to the auxiliary comparison, with no claim of uniqueness or necessity of this particular correction for the physical box.

The file \path{anc/sextic/worked.py} checks the rounded polynomial exactly. Here $\ell_6$ is a fixed endpoint used to scale the even part. No member-dependent normalization is used.

\FloatBarrier
\section{Structure and uniqueness at the loss of strict feasibility}\label{sec:structure}
\subsection{First-loss boxes}\label{sec:firstloss}
A robustly Hurwitz box is a \emph{first-loss box} if it admits a weak numerator but no common SPR numerator. The next proposition is the basis of the uniqueness and sharpness results of Section~\ref{sec:sharp}. In \eqref{eq:rows} take $d=n$ and put $m=\lfloor n/2\rfloor$.

\begin{proposition}[Structure at a first-loss box]\label{prop:firstloss}
Let $\mathcal P$ be a robustly Hurwitz box of order $n\ge2$ with a nondegenerate interval in each parity, and suppose that $\mathcal P$ has a weak numerator $b$ but no common SPR numerator. Then there are $q\ge1$ distinct finite nodes $t_i\ge0$, members $p_i\in\mathcal P$ (not necessarily vertices), weights $w_i>0$ and a number $\nu\ge0$ (the mass at infinity) such that, with $\delta_\infty=1$ if $\nu>0$ and $\delta_\infty=0$ otherwise,
\begin{gather}
 \sum_i w_iR(p_i,t_i)+\nu \mathbf e_n=0,\qquad q+\delta_\infty= n+1 ,\label{eq:dependence}\\
 H_{p_i}(t_i;b)=0\ \text{ for all }i,\qquad \nu b_n=0 .\label{eq:contacts}
\end{gather}
Moreover, let $\pi(t)=\prod_i(t-t_i)$, $z_i=w_iE_{p_i}(t_i)$ and $y_i=w_it_iO_{p_i}(t_i)$, and let $Z,Y$ be the polynomials of degree less than $q$ with $Z(t_i)=z_i\pi'(t_i)$ and $Y(t_i)=y_i\pi'(t_i)$ for all $i$. Then there is a constant $\kappa\ne0$ such that
\begin{equation}\label{eq:kappa}
 Z=\kappa\,O_b,\qquad Y=-\kappa\,E_b .
\end{equation}
\end{proposition}
In words: the weak numerator touches zero at $n+1$ tests, counting a test at infinite frequency; these tests are positively dependent; and the weighted components $z_i,-y_i$ are the values of $O_b$ and $E_b$ at the contact frequencies, up to the single constant $\kappa$ and the factors $\pi'(t_i)$. We call \eqref{eq:kappa} the \emph{interpolation identity}. In the count $q+\delta_\infty=n+1$, the inequality $\le$ comes from Carath\'eodory's theorem and the inequality $\ge$, which is the nontrivial part, from a degree count based on \eqref{eq:kappa}. If $0$ is a node we denote it by $t_0$; then $y_0=0$, $z_0=w_0a_0>0$ (with $a_0$ the constant coefficient of $p_0$), and \eqref{eq:contacts} gives $b_0=0$.
\begin{proof}
\emph{Separation.} For $t\in[0,\infty)$ let $\hat R(p,t)=R(p,t)/(1+t)^n$, and let $\hat R(p,\infty)=a_n\mathbf e_n$ be its limit as $t\to\infty$. The set $\mathcal S=\{\hat R(p,t):p\in\mathcal P,\,t\in[0,\infty]\}$ is compact. If $0\notin\operatorname{conv}\mathcal S$, a strictly separating vector $v$ satisfies $H_p(t;v)>0$ on $[0,\infty)$ and $v_na_n>0$ for all $p\in\mathcal P$, so $v$ is a common SPR numerator of $\mathcal P$: a contradiction. Hence $0$ is a combination, with positive weights, of finitely many elements of $\mathcal S$. The weak numerator $b$ has a nonnegative product with every element of $\mathcal S$ (at $t=\infty$ this is $a_nb_n\ge0$), so each element of the combination is orthogonal to $b$. By Carath\'eodory's theorem in the $n$-dimensional space $b^\perp$, at most $n+1$ of them suffice, again with positive weights. Rows with the same finite $t$ are merged: since $R(p,t)$ is affine in $p$ and $\mathcal P$ is convex, a positive combination of such rows is a positive multiple of $R(\bar p,t)$ for some $\bar p\in\mathcal P$; elements at $t=\infty$ are positive multiples of $\mathbf e_n$ and are merged into one term $\nu\mathbf e_n$. Merging does not increase the number of terms. This gives distinct finite nodes, weights $w_i>0$ and $\nu\ge0$ with
\begin{equation}\label{eq:dependence0}
 \sum_i w_iR(p_i,t_i)+\nu \mathbf e_n=0,\qquad q+\delta_\infty\le n+1 ,
\end{equation}
and \eqref{eq:contacts}. A node at $0$ contributes $w_0a_0\mathbf e_0$, and $z_0\mathbf e_0+\nu\mathbf e_n=0$ is impossible; so at least one node is positive. At a positive node $(z_i,y_i)\ne(0,0)$, because $p_i$ is Hurwitz and hence $p_i(i\sqrt{t_i})\ne0$.

\emph{Moments.} Read \eqref{eq:dependence0} column by column, using \eqref{eq:rows}; the unit vector $\mathbf e_n$ is the even column $k=m$ if $n=2m$ and the odd column $k=m$ if $n=2m+1$. For even $n=2m$,
\begin{align}
 \sum_iz_i(-t_i)^k&=-\nu\,\mathbf 1_{k=m}&&(0\le k\le m),\label{eq:evenmom}\\
 \sum_iy_i(-t_i)^k&=0&&(0\le k\le m-1),\label{eq:oddmom}
\end{align}
and for odd $n=2m+1$,
\begin{equation}\label{eq:oddnmom}
\begin{aligned}
 \sum_iz_i(-t_i)^k&=0&&(0\le k\le m),\\
 \sum_iy_i(-t_i)^k&=-\nu\,\mathbf 1_{k=m}&&(0\le k\le m).
\end{aligned}
\end{equation}
The contacts \eqref{eq:contacts} read
\begin{equation}\label{eq:contactzy}
 E_b(t_i)z_i+O_b(t_i)y_i=0\qquad\text{for all }i.
\end{equation}

\emph{Interpolation.} By partial fractions, $Z/\pi=\sum_iz_i/(t-t_i)=\sum_{k\ge0}t^{-k-1}\sum_iz_it_i^k$ near infinity, and likewise for $Y$. The vanishing moments therefore bound the degrees:
\begin{equation}\label{eq:ZYdeg}
\begin{aligned}
 n=2m:\quad&\deg Z\le q-m-2+\delta_\infty,\\ &\deg Y\le q-m-1;\\
 n=2m+1:\quad&\deg Z\le q-m-2,\\ &\deg Y\le q-m-2+\delta_\infty .
\end{aligned}
\end{equation}
By Lemma~\ref{lem:weak}(a), $\deg b\in\{n-1,n\}$, and $\delta_\infty=1$ forces $b_n=0$ by \eqref{eq:contacts}. For $n=2m$ this gives $\deg O_b=m-1$ and $\deg E_b\le m-\delta_\infty$; for $n=2m+1$ it gives $\deg E_b\le m$ and $\deg O_b\le m-\delta_\infty$. In both cases $\deg(E_bZ+O_bY)\le q-2$. By \eqref{eq:contactzy} this polynomial vanishes at the $q$ nodes, so it is zero. Since $E_b$ and $O_b$ are coprime (Lemma~\ref{lem:weak}(b)) and $O_b\ne0$, it follows that $Z=\kappa O_b$ and $Y=-\kappa E_b$ for a polynomial $\kappa$. (For $n=2$, Lemma~\ref{lem:weak}(a) admits $b=b_1s$, that is, $E_b=0$; then $O_b=b_1$ is a nonzero constant, $Y=0$, and $\kappa=Z/b_1$.) Here $\kappa\ne0$, because $Z=Y=0$ would make all $z_i,y_i$ vanish, which is excluded at a positive node.

\emph{Degree count.} If $\deg b=n$, then $\delta_\infty=0$, and the polynomial among $E_b,O_b$ that carries $b_n$ has degree $m$; with \eqref{eq:ZYdeg}, $m+\deg\kappa\le\deg Y\le q-m-1$ for $n=2m$ and $m+\deg\kappa\le\deg Z\le q-m-2$ for $n=2m+1$, that is, $q\ge n+1+\deg\kappa$. If $\deg b=n-1$, the polynomial that carries $b_{n-1}$ has degree $m-1$ for $n=2m$ (it is $O_b$, and $\deg Z\le q-m-2+\delta_\infty$) and degree $m$ for $n=2m+1$ (it is $E_b$, and $\deg Y\le q-m-2+\delta_\infty$); in both cases $q+\delta_\infty\ge n+1+\deg\kappa$. With \eqref{eq:dependence0} we conclude that $\kappa$ is a constant and $q+\delta_\infty=n+1$.
\end{proof}

\begin{remark}[Relation to prior work]\label{rem:lemma34}
For monic boxes of order five, the statements of Proposition~\ref{prop:firstloss} are in \cite[Propositions~3.3, 4.6 and~4.7]{quintic}, and a first-loss framework with convex separation is used at order seven in \cite[Proposition~3.1]{septic}. A corresponding statement for every order $n\ge3$, with a varying leading coefficient and contacts at zero and infinity, is \cite[Proposition~2.6]{sharp}. There the critical box is reached by uniform expansion from the center. Lemmas~\ref{lem:weak} and~\ref{lem:parity} have counterparts in \cite[Lemmas~2.5 and~2.1]{sharp}. We keep self-contained proofs in the form used below.
\end{remark}

\subsection{Uniqueness, sharp loss, and the number of tests}\label{sec:sharp}
The argument for uniqueness below also appears, for order eight, in \cite[Appendix~A]{sharp}.
\begin{proposition}[Uniqueness]\label{prop:unique}
Let $\mathcal P$ be a robustly Hurwitz box of order $n\ge2$ with a nondegenerate interval in each parity that has a weak numerator $b$ but no common SPR numerator. Then every weak numerator of $\mathcal P$ is a positive multiple of $b$.
\end{proposition}
\begin{proof}
Let $t_i,p_i,w_i,\nu,z_i,y_i$ be as in Proposition~\ref{prop:firstloss}, so that \eqref{eq:dependence} and \eqref{eq:contacts} hold with $q+\delta_\infty=n+1$. First let $v$ be a polynomial of degree at most $n$ with $R(p_i,t_i)v=0$ for all $i$, and with $v_n=0$ if $\nu>0$. At each node the pairs $(E_v(t_i),O_v(t_i))$ and $(E_b(t_i),O_b(t_i))$ are both orthogonal to $(z_i,y_i)$, which is not zero (at a node $t_i=0$ it is $(z_0,0)$ with $z_0>0$). Hence the polynomial $E_bO_v-O_bE_v$ vanishes at the $q$ nodes. Its degree is at most $n-1$, and at most $n-2$ if $\nu>0$, since then $b_n=v_n=0$; that is, at most $n-1-\delta_\infty<q$. So $E_bO_v=O_bE_v$, and by Lemma~\ref{lem:weak}(b) there is a polynomial $g$ with $E_v=gE_b$, $O_v=gO_b$, that is, $v(s)=g(-s^2)b(s)$. Since $\deg b\ge n-1$ and $\deg v\le n$, $g$ is a constant.

Now let $b'$ be any weak numerator. Pairing \eqref{eq:dependence} with $b'$ gives $\sum_iw_iH_{p_i}(t_i;b')+\nu b'_n=0$ with nonnegative terms, so all terms vanish and $b'=gb$ with a constant $g$, which is positive because both $b/p$ and $b'/p$ are positive on the positive real axis (proof of Lemma~\ref{lem:weak}).
\end{proof}

An obstruction at one width of an interval and a strict numerator at another leave a question between them: could a whole range of widths admit weak numerators but no strict ones? For a box that is widened in a single coordinate from a feasible face, the answer is no. For the contact argument below, see Yu et al.~\cite[Lemma~4.3]{quintic} for monic quintics and Xu et al.~\cite[proof of Proposition~2.6, Step~1]{sharp} for critical boxes.

\begin{lemma}[Contacts]\label{lem:contact}
Let $\mathcal P$ be a robustly Hurwitz box of order $n\ge2$ with a nondegenerate interval in each parity, let $b$ be a weak numerator, and let $H_p(t;b)=0$ for some $p\in\mathcal P$ and $0<t<\infty$. Then $E_b(t)\ne0$ and $O_b(t)\ne0$.
\end{lemma}
\begin{proof}
By Lemma~\ref{lem:weak}(b), $E_b(t)$ and $O_b(t)$ do not both vanish. Suppose $O_b(t)=0$. Then $E_b(t)E_p(t)=0$, so $E_p(t)=0$. Let $p'$ range over the members of $\mathcal P$ with the same even part as $p$ and arbitrary admissible odd part. For each of them $H_{p'}(t;b)=0$, and since $H_{p'}(\cdot\,;b)\ge0$ on $[0,\infty)$ and $t$ is an interior point, the derivative with respect to $t$ vanishes there:
\[
 E_b(t)E_p'(t)+tO_b'(t)O_{p'}(t)=0 .
\]
The values $O_{p'}(t)$ fill an interval of positive length, because some odd-index interval is nondegenerate and $t>0$. Hence $O_b'(t)=0$ and $E_b(t)E_p'(t)=0$, that is, $E_p(t)=E_p'(t)=0$. This contradicts the Hermite--Biehler theorem \cite{bck}, by which the positive roots of the even part and of the odd part of a Hurwitz polynomial are simple. The case $E_b(t)=0$ is symmetric: then $O_p(t)=0$, and varying the even part gives $E_b'(t)=0$ and $O_p'(t)=0$. (For $n\le3$ one of the two parts has degree at most one in $t$, and the corresponding case is trivial or does not occur.)
\end{proof}

The Lean project of \cite{sharp} treats arbitrary proper sub-boxes and continuous strictly nested families of robustly Hurwitz boxes (\path{robustFailure} and \path{transition} in \path{SPR.General.Direct}). For $n\ge3$, uniqueness up to a positive factor also follows from \path{exists_balance} and \path{Balance.line} in \path{SPR.General.Essential}. We give a direct proof for a single moving endpoint.

\begin{theorem}[One-sided enlargement]\label{thm:transition}
Let $\mathcal P$ be a robustly Hurwitz box of order $n\ge2$ with a nondegenerate interval in each parity. Let $[\ell_j,u_j]$ be a nondegenerate interval and let $\mathcal F$ be one of the two faces $a_j=\ell_j$, $a_j=u_j$ of $\mathcal P$. Suppose that $\mathcal F$ has a common SPR numerator $b^\circ$.
\begin{enumerate}
\item If $\mathcal P$ has a weak numerator, then every box $\mathcal P'$ with $\mathcal F\subset\mathcal P'\subset\mathcal P$ that is obtained by moving the endpoint of the $j$th interval opposite to $\mathcal F$ strictly inward has a common SPR numerator.
\item Let $\mathcal P(c)$, $c\in[1,\bar c]$, be the nested boxes obtained by moving that endpoint continuously and strictly monotonically, from $\mathcal P(1)=\mathcal F$ to $\mathcal P(\bar c)=\mathcal P$ (so $\mathcal P(c)\subset\mathcal P(c')$ for $c<c'$), and suppose that $\mathcal P$ has no common SPR numerator. Let $c_*$ be the supremum of the $c$ for which $\mathcal P(c)$ has one. Then $1<c_*\le\bar c$; $\mathcal P(c)$ has a common SPR numerator if and only if $c<c_*$; $\mathcal P(c_*)$ has a weak numerator, which is unique up to a positive factor; and $\mathcal P(c)$ has no weak numerator for $c>c_*$.
\end{enumerate}
\end{theorem}
\begin{proof}
(1) Let $b$ be a weak numerator of $\mathcal P$ and let $(p,t)$ be a contact, $H_p(t;b)=0$, with $p\in\mathcal P'$ and $0<t<\infty$. As a function of the single coefficient $a_j$ of $p$, the pairing is affine with slope $(-t)^kE_b(t)$ if $j=2k$ and $t(-t)^kO_b(t)$ if $j=2k+1$. By Lemma~\ref{lem:contact} the slope is not zero. The pairing is nonnegative for all $a_j\in[\ell_j,u_j]$ and vanishes at the value of $a_j$ in $p$, which must therefore be an endpoint of $[\ell_j,u_j]$. The only such endpoint in $\mathcal P'$ is the one on $\mathcal F$. So every contact of $b$ on $\mathcal P'$ at a positive finite frequency lies on $\mathcal F$.

Consider the continuous functions $h_b(p,t)=H_p(t;b)/(1+t)^n$ and $h_\circ(p,t)=H_p(t;b^\circ)/(1+t)^n$ on the compact set $\mathcal P'\times[0,\infty]$. The zero set of $h_b$ consists of contacts on $\mathcal F$ at positive finite frequencies, where $h_\circ>0$ because $b^\circ$ is a strict numerator of $\mathcal F$, and of points with $t=0$ or $t=\infty$, where $h_\circ$ equals $a_0b^\circ_0>0$ or $a_nb^\circ_n>0$. Hence $h_\circ>0$ on a neighborhood of the zero set of $h_b$, while $h_b$ has a positive minimum on the complement of that neighborhood and $h_b\ge0$ everywhere. For small $\epsilon>0$ the polynomial $b+\epsilon b^\circ$ therefore has $h>0$ on $\mathcal P'\times[0,\infty]$; it has exact degree $n$ because its leading coefficient is $b_n+\epsilon b^\circ_n>0$. It is a common SPR numerator of $\mathcal P'$.

(2) The set of $c$ for which $\mathcal P(c)$ has a common SPR numerator contains $1$, is an interval by nesting, and is relatively open by the margin of Lemma~\ref{lem:strict}; it does not contain $\bar c$. Hence $1<c_*\le\bar c$, the box $\mathcal P(c_*)$ has no common SPR numerator, and every $c<c_*$ has one. Normalizing strict numerators of $\mathcal P(c_k)$, $c_k\uparrow c_*$, to unit norm and passing to a limit gives a weak numerator of $\mathcal P(c_*)$. Indeed, each member of $\mathcal P(c_*)$ is the limit of members of the approaching boxes, obtained by clipping the changing coefficient to its current interval. Passing to the limit for each fixed frequency preserves the weak inequalities. The limit numerator has unit norm. If some $\mathcal P(c)$ with $c>c_*$ had a weak numerator, then item~1, applied to $\mathcal P(c)$ and $\mathcal P'=\mathcal P(c_*)$, would give $\mathcal P(c_*)$ a common SPR numerator. Uniqueness is Proposition~\ref{prop:unique}; note that $\mathcal P(c_*)$ has a nondegenerate interval in each parity, by Lemma~\ref{lem:parity}.
\end{proof}

Lemma~\ref{lem:contact} and Theorem~\ref{thm:transition} use the independence of the coefficients twice: they vary one parity while a contact is held fixed, and they let a single coefficient traverse its whole interval. A general polytope of polynomials allows neither.

\emph{Finite reduction.} For the classical semi-infinite programming background see \cite{hk}. The lower count here uses independence of the evaluation rows.

\begin{proposition}[Minimal number of tests]\label{prop:min}
Let $\mathcal P$ be a robustly Hurwitz box of order $n$.
\begin{enumerate}
\item No set of at most $n+1$ pairs $(p_i,t_i)$, $p_i\in\mathcal P$, $t_i>0$, has the property that every nonzero polynomial $b$ of degree at most $n$ satisfies $H_{p_i}(t_i;b)<0$ for some $i$.
\item If $\mathcal P$ has no weak numerator, there is such a set with $n+2$ pairs, in which the $p_i$ are Kharitonov polynomials of $\mathcal P$ and the $t_i$ are distinct positive rational numbers.
\end{enumerate}
\end{proposition}
\begin{proof}
Put $d=n$, so that the rows \eqref{eq:rows} lie in $\RR^{n+1}$.

(1) If the matrix of at most $n+1$ rows has a nonzero kernel vector $b$, all pairings of $b$ vanish. Otherwise it is square and invertible, and some $b\ne0$ is mapped to the vector with all entries one. In neither case is $b$ excluded.

(2) Since there is no weak numerator, for every $b$ on the unit sphere of $\RR^{n+1}$ there are $p\in\mathcal P$ and $t\ge0$ with $H_p(t;b)<0$; by Lemma~\ref{lem:vertex} $p$ can be taken to be a vertex, and by continuity $t>0$. The sets $\{b:H_p(t;b)<0\}$ are open and cover the sphere, so finitely many tests $(p_i,t_i)$, $1\le i\le q_0$, suffice, and $\max_b\min_iH_{p_i}(t_i;b)<0$ on the sphere. This property persists under sufficiently small perturbations of the $t_i$.

For a fixed vertex $p$ and any nonzero vector $v$, the polynomial $t\mapsto R(p,t)v=H_p(t;v)$ is not identically zero. Otherwise $\re(v/p)$ would vanish on the imaginary axis, so the rational function $F=v/p$ would satisfy $F(s)+F(-s)=0$; its poles would then be symmetric about the origin, which is impossible for the poles of a function with Hurwitz denominator unless there are none, and a proper function without poles is a constant, which is zero by oddness. Consequently, for any proper subspace $V\subset\RR^{n+1}$ and any vertex $p$, the row $R(p,t)$ lies in $V$ for only finitely many $t$. Perturb the $t_i$ one after another to distinct positive rationals by amounts so small that the covering property is kept, and such that each new row avoids the span of every set of at most $n$ of the rows already fixed. Then every set of at most $n+1$ of the rows is linearly independent.

By the separation theorem, $0$ lies in the convex hull of the $q_0$ rows, since no $b$ has positive pairings with all of them. Choose a subset of minimal size whose convex hull contains $0$; all its weights are positive. A linearly independent set has no such dependence, so the subset has at least $n+2$ rows, and by Carath\'eodory's theorem at most $n+2$. Any $n+1$ of them are independent, so the rank is $n+1$, and Lemma~\ref{lem:finite} applies.
\end{proof}
When no weak numerator exists, exactly $n+2$ finite tests are necessary and sufficient to exclude every nonzero real coefficient vector by the tests alone. If one uses the nonnegativity of the coefficients of a weak numerator, at most $n+1$ tests suffice (\path{robustFailure} in the Lean project of \cite{sharp}). At first loss, $n+1$ contacts carry the dependence. The proof of item~2 is the standard reduction of a semi-infinite system of linear inequalities to a finite subsystem by compactness and Carath\'eodory's theorem.

\FloatBarrier
\section{A ninth-order obstruction}\label{sec:nine}
For $c\ge1$ let $\mathcal P(c)$ be the ninth-order box with the intervals $[\ell_j,u_j]$ of Table~\ref{tab:box} for $j\le8$ and with the leading interval $a_9\in[u_9/c,\,u_9]$. These boxes increase with $c$; the endpoint ratio $c=u_9/\ell_9$ of the leading interval is the only parameter, and $\mathcal P(1)$ is the face $a_9=u_9$, a monic box after scaling.

We adapted the endpoint pattern of the monic order-ten box in \cite[Appendix~A]{ten}. There $a_9$ already varies. Omitting the fixed top term makes $a_9$ the leading coefficient. We change the upper endpoints and use ratios $10^{-30}$ and $1-10^{-12}$ in place of $10^{-240}$ and $1-10^{-300}$. The earlier construction starts at order ten with twelve tests in eleven coordinates and lifts to higher orders \cite[Prop.~3.2 and Lemma~3.4]{ten}. It concerns orders ten and higher. At order nine we check stability anew and construct eleven tests in ten coordinates. By \cite[Thm.~2.3]{ten}, existence holds if $\ell_j/u_j\le10^{-5}$ for every interior index. Here four interior intervals have ratio $1-10^{-12}$.

\begin{table}[H]\centering
\begin{minipage}[t]{.495\linewidth}\centering
\caption{The endpoints of $\mathcal P(c)$. Multiply the last two columns to recover $\ell_j$. All entries are exact.}\label{tab:box}
\begin{tabular}{rll}\toprule $j$&$u_j$&$\ell_j/u_j$\\\midrule
\TableBoxRows
\bottomrule\end{tabular}
\end{minipage}\hfill
\begin{minipage}[t]{.485\linewidth}\centering
\caption{The eleven tests at $c_+$. Vertex indices follow Section~\ref{sec:formulation}. The squared frequencies $t_i$ are exact.}\label{tab:tests}
\begin{tabular}{rcl}\toprule Test $i$&Vertex&$t_i$\\\midrule
\TableSharpTestRows
\bottomrule\end{tabular}
\end{minipage}
\end{table}

\begin{theorem}[Detailed form of Theorem~\ref{nine}]\label{thm:nonic}
Let $c_-=\cminus$ and $c_+=\cplus$. All statements refer to $c\in[1,10^6]$.
\begin{enumerate}
\item \emph{Stability.} $\mathcal P(c)$ is robustly Hurwitz for every $1\le c\le10^6$.
\item \emph{Feasible side.} The polynomial $b^{(1)}$ of Table~\ref{tab:feasible} (Appendix~\ref{app:nonic}) is a common SPR numerator of $\mathcal P(c_-)$, hence of $\mathcal P(c)$ for every $1\le c\le c_-$. In particular the monic face $\mathcal P(1)$ has a common SPR numerator.
\item \emph{Infeasible side.} Let $(p_i,t_i)$ be the eleven tests of Table~\ref{tab:tests}, where $p_i$ is the indicated Kharitonov polynomial of $\mathcal P(c_+)$. For every nonzero real polynomial $b$ of degree at most nine, $H_{p_i}(t_i;b)<0$ for some $i$. Hence $\mathcal P(c)$ has no weak numerator for $c_+\le c\le10^6$.
\item \emph{Sharp threshold.} There is a number $c_*$ with
\begin{equation}\label{eq:bracket}
 \cminus<c_*<\cplus
\end{equation}
such that, for $c\in[1,10^6]$, $\mathcal P(c)$ has a common SPR numerator if and only if $c<c_*$; and $\mathcal P(c_*)$ has a weak numerator.
\item \emph{Uniqueness.} The weak numerator of $\mathcal P(c_*)$ is unique up to a positive factor, and $\mathcal P(c)$ has no weak numerator for $c_*<c\le10^6$.
\end{enumerate}
In particular $G_9$ is false: robust stability of a ninth-order box does not guarantee a common SPR numerator of degree nine.
\end{theorem}
Items~1--4 rest on exact finite computations and on Lemmas~\ref{lem:vertex}, \ref{lem:strict} and~\ref{lem:finite} only; item~5 uses Theorem~\ref{thm:transition}. The restriction to $c\le10^6$ is needed for item~1 only: the eleven tests of item~3 belong to $\mathcal P(c)$ for every $c\ge c_+$. Item~3 excludes all numerators of degree at most nine in the weak sense; this covers every proper ratio $b/p$, in particular the equal-degree case of Definition~\ref{def:num}. Proposition~\ref{prop:anydegree} below extends the exclusion to every polynomial for which the ratios are positive real. Rational multipliers are not excluded: on the verified Hurwitz path they exist by \cite[Corollary~3.1]{anderson}, and we have not determined the least order of one for $\mathcal P(c)$, $c>c_*$.

The obstruction appears on the path $c\mapsto\mathcal P(c)$ when the leading interval alone is widened: the monic face is feasible, and all other intervals are the same for all $c$. This is a statement about this path. By itself it does not show that an uncertain leading coefficient is needed for an obstruction at order nine. That stronger statement follows from the monic ninth-order theorem $M_9$ of \cite{sharp}. A critical ratio on a different path is shown to exist in \cite[Proposition~C.3]{sharp}. There the marginal intervals after normalization are fixed, and the normalized family shrinks as the ratio increases.
\begin{proof}
All computations are in exact rational or integer arithmetic; Appendix~\ref{app:repro} names the programs.

(1) The nine leading principal minors of the Hurwitz matrix are positive at each of the four Kharitonov polynomials of $\mathcal P(10^6)$; by Kharitonov's theorem $\mathcal P(10^6)$ is robustly Hurwitz, and $\mathcal P(c)\subset\mathcal P(10^6)$.

(2) All coefficients of $b^{(1)}$ are positive, and for each of the four Kharitonov polynomials of $\mathcal P(c_-)$ the pairing \eqref{eq:pairing} is a polynomial of degree nine in $t$ with positive constant and leading coefficients and no root in $[0,\infty)$. The last fact is verified by integer Bernstein subdivision on the compactified half-axis: after the substitution $t=z/(1-z)$ and multiplication by $(1-z)^9$, repeated bisection of $[0,1]$ ends with $332$, $321$, $450$ and $457$ subintervals, respectively, on each of which all Bernstein coefficients are positive. A second program confirms it by Sturm sequences, with the variation counts $(V(0^+),V(+\infty))=(2,2),(4,4),(4,4),(3,3)$ in the vertex order $0,1,2,3$. Lemma~\ref{lem:vertex} extends positivity to the box, and nesting to smaller $c$.

(3) Let $R$ be the $11\times10$ matrix of the rows \eqref{eq:rows} with $d=9$. The eleven signed maximal minors $w_i=(-1)^i\det R_{\hat\imath}$, where $R_{\hat\imath}$ is $R$ with row $i$ deleted, satisfy $w^TR=0$ (Laplace expansion of a determinant with a repeated column). They are all positive after a common change of sign. So $R$ has rank ten and a positive dependence, and Lemma~\ref{lem:finite} applies. Indeed, $Rb\ge0$ and $w^TRb=0$ force $Rb=0$ since $w>0$, and full column rank forces $b=0$. The Kharitonov polynomials of $\mathcal P(c_+)$ belong to every larger box of the family, so $\mathcal P(c)$ has no weak numerator for $c_+\le c\le10^6$.

(4) Let $c_*$ be the supremum of the $c\in[1,10^6]$ for which $\mathcal P(c)$ has a common SPR numerator. By nesting, every $c<c_*$ has one, and $c_-\le c_*\le c_+$ by (2) and (3). A common SPR numerator of $\mathcal P(c)$ has the margin $\epsilon_0$ of Lemma~\ref{lem:strict}; moving the endpoint $u_9/c$ of the leading interval by $\delta$ changes the pairing by at most $|\delta|\,t^5|O_b(t)|\le C|\delta|(1+t)^9$, so the same polynomial serves $\mathcal P(c')$ for $c'$ slightly larger than $c$. Hence the set of feasible $c$ is open in $[1,10^6]$: $c_*>c_-$, and $\mathcal P(c_*)$ has no common SPR numerator. Take $c_k\uparrow c_*$ and common SPR numerators $b^{(k)}$ of $\mathcal P(c_k)$ with unit coefficient norm. A limit point $b$ is nonzero, has degree at most nine, and satisfies $H_p(t;b)\ge0$ for all $t\ge0$ and all $p$ in the closure of $\bigcup_k\mathcal P(c_k)$, which is $\mathcal P(c_*)$. So $\mathcal P(c_*)$ has a weak numerator; by (3) $\mathcal P(c_+)$ has none, hence $c_*\ne c_+$.

(5) The boxes $\mathcal P(c)$ arise from the face $\mathcal P(1)$, which has a common SPR numerator, by moving one endpoint of one interval, and each has nondegenerate intervals in both parities. Theorem~\ref{thm:transition}, applied with $\bar c=10^6$, gives uniqueness and the absence of weak numerators for $c>c_*$.
\end{proof}

\begin{proposition}[Anatomy of the obstruction]\label{prop:anatomy}
The family of Theorem~\ref{thm:nonic} has the following properties.
\begin{enumerate}
\item \emph{Two feasible sub-boxes.} $\mathcal P(10^6)$ is the union of the two overlapping sub-boxes $a_9/u_9\in[10^{-6},1/5]$ and $a_9/u_9\in[199999/10^6,1]$, each of which has a common SPR numerator (Table~\ref{tab:cover}, Appendix~\ref{app:nonic}).
\item \emph{Three vertices out of four.} For $c=c_+$ and for $c=10^6$, every three of the four Kharitonov polynomials of $\mathcal P(c)$ have a common SPR numerator of degree nine, whereas the four together have none. Every two of them have one, for every $c\le10^6$, by \cite[Theorem~1]{ywa} and Proposition~\ref{prop:polytope}.
\end{enumerate}
\end{proposition}
\begin{proof}
(1) Since $199999/10^6<1/5$, the two sub-boxes cover $\mathcal P(10^6)$. For each of the two polynomials of Table~\ref{tab:cover} and each of the four Kharitonov polynomials of its sub-box, the pairing has positive constant and leading coefficients and no root in $(0,\infty)$, by Sturm sequences (Appendix~\ref{app:nonic}). (2) For each of the eight cases the ancillary data \cite{data} list a polynomial with rational coefficients whose pairings with the three Kharitonov polynomials in question have degree nine, positive constant and leading coefficients and no root in $(0,\infty)$, by Sturm sequences. The four together have no numerator by Theorem~\ref{thm:nonic}, item~3.
\end{proof}
For both $c=c_+$ and $c=10^6$, the dimension argument after Proposition~\ref{prop:polytope} makes $\mathcal Q$ a robustly Hurwitz monic planar quadrilateral. Each triangle spanned by three of its vertices admits a common ninth-degree SPR numerator, by positive scaling and affinity of the pairing. The full quadrilateral admits none. The four triangles are selected by vertex triples. No assertion about arbitrary triples of interior points is needed. Likewise the separate designs on the covering sub-boxes cannot be combined into one common design. The smaller box $\mathcal P(c_+)$ already fails.

\begin{proposition}[No positive-real ratio with a polynomial numerator]\label{prop:anydegree}
Let $c\ge c_+$. There is no nonzero real polynomial $b$, of any degree, such that $b/p$ is positive real for every $p\in\mathcal P(c)$. More precisely, with the tests and the weights $w_i>0$ of Theorem~\ref{thm:nonic}, item~3, every real polynomial $b$ of degree at most ten satisfies
\begin{equation}\label{eq:anydegree}
\begin{aligned}
 \sum_iw_iH_{p_i}(t_i;b)&=\gamma_Tb_{10},\\
 \gamma_T&=\sum_iw_i(-t_i)^5E_{p_i}(t_i)<0,
\end{aligned}
\end{equation}
so that $H_{p_i}(t_i;b)<0$ for some $i$ whenever $b\ne0$ and $b_{10}\ge0$.
\end{proposition}
\begin{proof}
The pairing \eqref{eq:pairing} equals $\re\bigl(b(i\omega)\overline{p(i\omega)}\bigr)$ for a real polynomial $b$ of any degree. For $\deg b\le10$ its row of coefficients has the ten entries of the case $d=9$ and the eleventh entry $(-t)^5E_p(t)$. The weights annihilate the first ten columns, which gives the identity in \eqref{eq:anydegree}; the sign of $\gamma_T$ is an exact evaluation. If $b_{10}\ge0$ and all eleven pairings were nonnegative, the identity would give $b_{10}=0$ and the vanishing of all eleven pairings; then $\deg b\le9$, and $b=0$ by the rank of $R$.

Now let $b\ne0$ be a real polynomial such that $b/p_i$ is positive real for each of the eleven $p_i$, which belong to $\mathcal P(c)$ for every $c\ge c_+$ and are Hurwitz of degree nine with leading coefficient $a_9>0$. Put $k=\deg b-9$. As $|s|\to\infty$, $b(s)/p_i(s)=(b_{\deg b}/a_9)\,s^k(1+o(1))$ uniformly in $\arg s$. If $k\ge2$, the real part of $s^k$ is positive on the positive real axis and negative on the ray $\arg s=\pi/k$ (for $k\ge3$) or $\arg s=\pi/3$ (for $k=2$), both in $\re s>0$; so $\re(b/p_i)$ is negative somewhere in the open right half-plane, whatever the sign of the leading coefficient of $b$. If $k=1$, the positive real axis gives $b_{10}>0$. Hence $\deg b\le10$ and $b_{10}\ge0$. Since $p_i$ has no zero in $\re s\ge0$, $b/p_i$ is continuous on the closed half-plane, and $\re(b/p_i)(i\omega)=H_{p_i}(\omega^2;b)/|p_i(i\omega)|^2\ge0$. This contradicts the first part.
\end{proof}
Positive realness is essential in Proposition~\ref{prop:anydegree}. The inequality \eqref{eq:spr} alone is weaker. On $\mathcal P(c_+)$ and $\mathcal P(10^6)$ it holds for polynomials of degree ten with $b_{10}<0$ \cite{data}. If no degree is prescribed, it holds on every robustly Hurwitz box for $b(s)=(1-s)^MB(s)$ with $B$ and $M$ as in \cite[Corollary~3.1]{anderson}, since $\re\bigl(b(i\omega)\overline{p(i\omega)}\bigr)=\re\bigl(p(i\omega)(1+i\omega)^M\overline{B(i\omega)}\bigr)>0$. The degree-ten examples have negative leading ratio. For $M>0$ the latter polynomial vanishes at $s=1$. Neither yields a positive-real ratio. Let $c_{**}$ be the supremum of the $c$ for which some nonzero polynomial gives positive-real ratios with all members of $\mathcal P(c)$; then $c_*\le c_{**}\le c_+$, so admitting all degrees does not move the bracket \eqref{eq:bracket}. We do not know whether $c_{**}=c_*$. For the box in \cite[Theorem~2.4]{sharp} strict pairings remain impossible after adding a term $\lambda s^{-1}+\mu s^{10}$ with $\lambda+\mu\ge0$.

\begin{remark}[Eleven tests are the minimum]\label{rem:eleven}
By Proposition~\ref{prop:min}, no set of fewer than $n+2=11$ tests can exclude all nonzero polynomials of degree at most nine, so the certificate in item~3 has the minimal size. The six symmetrized tests of \cite[Table~5]{sharp} also combine eleven ordinary tests. Ten finite tests suffice together with the test at infinite frequency, that is, the sign condition $b_9\ge0$ satisfied by every weak numerator: for the ten tests $i\ne2$ of Table~\ref{tab:tests} on $\mathcal P(c_+)$, the $10\times10$ matrix $\widetilde R(c_+)$ of their rows is nonsingular and the solution $w$ of $\widetilde R(c_+)^Tw=-\ell_7\mathbf e_9$ has ten positive entries, so that $\sum_iw_iH_{p_i}(t_i;b)=-\ell_7b_9$.
\end{remark}

\begin{remark}[Normalization is not a reduction]\label{rem:cover}
For $\mathcal P(10^6)$ the monic enclosure \eqref{eq:enclosure}, and even the smallest monic \emph{box} containing the four normalized Kharitonov polynomials, is not Hurwitz (Appendix~\ref{app:nonic}); no monic interval theorem applies to it. Their convex hull $\mathcal Q$ is Hurwitz (Proposition~\ref{prop:polytope}); it gives equivalent tests for $\mathcal P(10^6)$ and has no common SPR numerator.
\end{remark}

\begin{remark}[The printed digits matter]\label{rem:thin}
The certificate of item~2 is valid but has a thin margin, because $c_-$ lies within $3\times10^{-9}$ of the estimated threshold and $b^{(1)}$ is tuned to $c_-$: the same polynomial is a common SPR numerator of $\mathcal P(c_-+10^{-14})$ and is no longer one for $\mathcal P(c_-+10^{-13})$ (both checked exactly). The $36$-digit coefficients of Table~\ref{tab:feasible} and the test frequencies of Table~\ref{tab:tests} must therefore be used exactly as printed; nothing may be rounded, and the weights of the dependence in item~3 span several hundred orders of magnitude, so that ordinary floating-point sign checks are unreliable. The earlier certificates kept in the ancillary data give the wider but robust bracket $9.124823<c_*<9.127493$.
\end{remark}

\FloatBarrier
\section{Verification}\label{verify}
The finite part of the proof of Theorem~\ref{six} consists of the 28 sign polynomials of Appendix~\ref{S:bounds}, whose expansions are verified by the exact integer program \path{anc/sextic/GSPR6_signs.py}. For Theorem~\ref{nine}, Tables~\ref{tab:box}, \ref{tab:tests} and~\ref{tab:feasible} contain all the data, and the standard-library program \path{anc/nonic/verify_g9.py} repeats the three finite tests from the printed tables. Appendix~\ref{app:repro} lists all programs. Two Lean~4 projects accompany the article. The existence statement of Theorem~\ref{six} is \path{G6.generalized_six} in \path{anc/lean/order6}. It covers seven independent closed intervals, including intervals of zero width, and one numerator of exact degree six. The upper-endpoint counterexample is \path{SPR9.r14_counterexample} and \path{SPR9.not_G9} in \path{anc/lean/order9}. Its stability proof uses disjoint root intervals and interlacing instead of Hurwitz minors. The finite computations in both projects are evaluated by the Lean kernel, and both main results depend only on the three standard axioms of Lean. The computation of the sextic numerator from the interval endpoints and the sharp transition are proved in this article and are not part of these projects.

\section*{Acknowledgment}
In the course of this research, the authors used ChatGPT and Claude to support mathematical analysis, computational verification, proof development, and manuscript preparation.

\FloatBarrier
\appendix
\section{Two uniform inequalities for the sextic construction}\label{S:bounds}
Use the notation of Section~\ref{sec:six}. The first subsection of this appendix proves \eqref{eq:innerbound}. The remaining subsections justify \eqref{eq:choose} by reducing the gain constraints to polynomial inequalities.

\subsection{The upper odd endpoint}\label{app:inner}
\paragraph{Position of the interpolation point.}
Initially keep $A$ general and write $d=A-a$, $e=B-A$, $f=b-B$, $g=c-b$. From $W(A)\le W(B)$ we get $d(e+2f+g)\le f(f+g)$, hence $d<f$. Also $W(c)>(r-1)c^3$ implies $C>rc$. Denote the four weights by their nodes. The inequality $W'(A)>0$ implies $w_c(c-B)>w_A e$ (use $c-a>b-A$). Hence $\Omega(\rho-B)>w_b f$. Conversely $w_A(b-A)>w_c(c-b)$ follows from
\[
 (C-A)(c-B)>r(c-a)(c-b),
\]
since $(c-A)(c-B)-(c-a)(c-b)=f(c-A)-dg>0$. Thus $B<\rho<b$. We need the sharper estimate
\[
 \rho-B>\frac{df}{b-a},\qquad \rho-A>\frac{(B-a)(b-A)}{b-a}.
\]
The two forms are equivalent since $(B-a)(b-A)-(B-A)(b-a)=df$. Split $\Omega[(b-a)(\rho-B)-df]$ as
\begin{align*}
 &w_bf(e+f)-w_Bdf\\
 &\quad +w_c[dg+(f+g)(e+f)]-w_A(d+e)(e+f).
\end{align*}
The first difference is positive by $(C-a)(2d+e)<r(b-a)(c-a)$ from $W'(a)>0$ and $(2d+e)(c-B)>d(c-a)$. For the second use the same bound with $C-A<C-a$ and
\[
 (2d+e)[dg+(f+g)(e+f)]-(b-a)(d+e)(f+g)
 =d[(2d+e)g+(f+g)(f-d)]>0.
\]

\paragraph{The central interval.}
Put $u=\sum_i w_i(z_i-\rho)^2$, $K=\Omega(\rho-A)(\rho-B)(b-\rho)(c-\rho)$. Both outside weights exceed $r/(c-A)^2$, and both inside weights exceed $r/(mf^2)$. Pairwise completion of squares gives $u>r/2+r/(2m)\ge r/m$. Interpolation and division yield, for constants $v,v'$,
\[
 J=\frac{G_1}{t-\rho}=ut+v-\frac K{t-\rho},\qquad
 T=-\frac{E_-}{mV}=\frac rm t+v'-\frac{k}{t-B},
 \quad k=\frac rm(B-a)(c-B).
\]
In particular $J(b)=T(b)$. Using $\Omega(\rho-B)>w_b f$, the estimate for $\rho-A$ and $(c-\rho)/(b-\rho)>(c-B)/f$ gives $K/(b-\rho)^2>k/f^2$. Thus $J'-T'>0$ for $\rho<t\le b$, by comparing $(t-B)/(t-\rho)$ with its value at $b$. Therefore
\[
 S_{-,mV}=m(t-\rho)(t-B)(J-T)/(t-b)>0
\]
with the derivative at $b$. On $[B,\rho]$, $G_1<0$ by its node signs, $E_-<0$ and $V\le0$, so the two summands of the numerator of $S_{-,mV}$ are nonnegative and cannot vanish together.

\paragraph{Above the central interval.}
Divide all root coordinates and $t$ by $f$, recomputing weights, and reuse the letters so $f=1$. Write $\theta=\rho-B$, $F_*=1+e$, $G_*=1+g$, $L=1+e+g$, $H_*=1+L$, $m_0=\max(1,L/(1+2g))$. For $t=b+x$, $x\ge0$, set $K_1=K/(1-\theta)$. Subtract the two values at $b$ to obtain
\[
 \frac{S_{-,mV}}{m(t-\rho)(t-B)}
 =u-r/m+\frac{K_1}{x+1-\theta}-\frac{k}{x+1}.
\]
The position bound gives $K_1>(r/m)(e+d)(G_*-\theta)$. 
For every $y>\theta$, completing the square gives
\[
 \frac{k}{y}-\frac{K_1}{y-\theta}
 \le \frac{(\sqrt{k}-\sqrt{K_1})_+^2}{\theta}.
\]
Indeed, if $K_1\ge k$ the left side is strictly negative and tends to
zero at infinity. If $K_1<k$, multiplying the difference between
the right and left sides by $\theta y(y-\theta)$ gives
$\big((\sqrt{k}-\sqrt{K_1})y-\theta\sqrt{k}\big)^2$.
 Since $\sqrt{G_*(G_*-\theta)}\ge G_*-\theta$, this upper bound is strictly less than $(r/m)(e+d)\theta/(4G_*-3\theta)$. It remains to show
\begin{align}
 \frac{mu}{r}-1&\ge
 \theta^2+(1+d/F_*)(1-\theta)^2-1
 +m_0\left[\frac{(e+\theta)^2}{F_* L}
 +\frac{(G_*-\theta)^2(1+d/L)}{G_* L}\right]\nonumber\\
 &\ge\frac{(e+d)\theta}{4G_*-3\theta}.\label{eq:central}
\end{align}
The first line uses $w_A/r\ge1/(F_*L)$, $mw_B/r\ge1$, $mw_b/r=1+d/F_*$, $w_c/r=(1+d/L)/(G_*L)$ and \eqref{eq:oddenclosure}. For the second inequality the difference is affine in $d\in[0,G_*/H_*]$. Test both endpoints. Parametrize $(e,g)=(x+y,y)$ or $(x,x+y)$ for $x,y\ge0$, and write $\theta=Y/Z$ with $Y=i+(i+1)w$, $Z=4(1+w)$, $i=0,1,2,3$, $w\ge0$. With $V_*=1+2g$ in the first region and $1$ in the second, multiply the difference by
\[
 H_* F_* G_* L^2 V_* Z^2(4G_*Z-3Y)>0.
\]
The function \texttt{inner} of \path{anc/sextic/GSPR6_signs.py} expands these 16 polynomials. All 1910 nonzero coefficients are positive. Continuity covers the endpoints of the four subintervals.

For $t>b$ the correction with $E_+$ is positive as well since $t-\rho>0$ and $E_+>E_-$. At $b$ the undivided correction for $E_+$ is strictly positive. Reversal completes the other half. Indeed the transformation of $(F_0,G_0)$ in Section~\ref{sec:six} sends $F_1$ to $rabc\,\rho\,t(t-1/\rho)/(Ac)^2$. The transformed pair still satisfies the four contact equations. Their interpolation consistency fixes $\rho'=1/\rho$ uniquely, and the values then fix the quadratic $G'_1$ up to the same positive multiplier. Reversing twice gives the claim on the left and for the other central pairing.

\subsection{Maximum correction demand on the translated face}
From here through Appendix~\ref{app:guards} all letters denote the translated data with $a=0$, $A=1$. Strict coefficient positivity gives
\[
 r(b+c)<1+B+C,\qquad B+(B+1)C<rbc .
\]
Use new variables $d=b-B-1$, $e=c-B-1$. The width estimate from Appendix~\ref{app:inner} gives $f=b-B>1$. Eliminating $C$ yields $de>(1+B)^2-(1+B+B^2)/r\ge B$. In \eqref{eq:gain},
\[
 D_0=K_R-H_R=\frac{(C-1)(B-1)+r(c-b)}{(c-1)^2}>0,
\]
so $S(t)>0$ for $0\le t<1$. If $x=B/C\le1/2$, the derivative of $(1-t/x)/(1-t)^2$ has the sign of $2x-1-t$ on $[0,x]$. Moreover $S(t)/(1-t)^2=X+[(\rho-t)/(1-t)][K/(1-t)-H_R]$ is increasing. Dividing both numerator and denominator by $(1-t)^2$ shows that $(-P/S)_+$ attains its maximum at zero.

If $x>1/2$, then $2B>C>b+c-1-B>B+1+2\sqrt B$, so $B>3+2\sqrt2$, $r<2$, $c-1>B$. Since $2f<b+c-2B<B+1$ and $c-1>B+f-1$, one has $f/(c-1)<B/(2B-1)<3/5$. In node order the bounds for $f^2w_i$ are $18/25,B/2,12/5,36/25$: use $(C-1)/(b-1)<2$, $c-B>2$, $rb/(b-1)<12/5$ for the first three, and directly for the last
\[
 f^2w_c=r\frac{c}{c-1}\frac f{c-1}\frac f{c-B}
 <2\cdot\frac65\cdot\frac35=\frac{36}{25}.
\]
It follows that $X\le\Omega f^2/4<57/50+B/8<B/2-1$. Also $D_0(c-1)<2B$ since $(C-1)/(c-1)<2$ and $r(c-b)/(c-1)<2$. Consequently $(X+D_0)(c-1)<2B(X+1)<B^2<\rho r(b-1)$, giving
\[
 S(t)-(1-t)S(0)=t[(\rho-t)K-(1-t)(X+D_0)]\ge0 .
\]
Finally $T(1/x-1)=mrb^2/(C-1)>1$, whence $-P(t)/(1-t)\le T[1-(1/x-1)t]-(1-t)\le T-1$. This proves the asserted formula for $L_*$ in both regimes.

\subsection{Elimination of the two gains}
Fix $B,b,c,D=(C-1)/r$, write $u=1/r$, $q=D-(B-1)u$,
and use a bar to mean division by $r$. Since $r\ge1$ and
$r(b+c)<1+B+C$, $B+(1+B)C<rbc$, we have
\begin{align*}
 b+c-B-2 &\le b+c-\frac{B+2}{r}< D,\\
 D &< \frac{bc}{1+B}-\frac{1+2B}{r(1+B)}
    < \frac{bc}{1+B}.
\end{align*}
In particular $D>c-1$ because $b-B>1$. The lower bound
$b+c-B-1$ applies to $1+D$ at the endpoint $u=1$.
Define
\begin{align*}
 I&=\bar\Omega(\rho-B)=\frac{c-D(B-1)/(b-1)}{(c-1)^2}+\frac b{m(b-1)f},\\
 J&=\bar\Omega(b-\rho)=\frac{D-c(c-b)/(c-B)}{(c-1)^2}+\frac q{mf(c-B)} .
\end{align*}
The constant parts are positive by the bounds on $D$ and $f>1$. If $F(z)=\alpha(z-B)+\gamma(b-z)$, $\alpha,\gamma\ge0$, then
$F(\rho)/\bar X=\alpha/J+\gamma/I$. Introduce $\mu=\lambda r\bar X$. Each upper constraint reads $1-\mu(\bar U_i/\bar X-1)>0$. Its first factor in $U_i$ is affine and nonnegative on $[B,b]$. After division by $r$, the other factor is independent of $m$ and has derivative in $u$ equal to $0$ on the right and $1-(c-B)y\ge0$ on the left. Nonpositive factors impose no constraint. Thus increasing $m$ or $u$ can only tighten an active upper bound.

Take $F(z)=z[D(B-1)+(c-b)]/(c-1)^2$. The lower threshold $X L_*$ for $\mu$ is
\[
 \frac{(b^2Bu/(Dq)-1/m)_+}{1/m+\alpha/(mJ)+\gamma/(mI)}
 =\frac{(mb^2Bu/D-q)_+}{q+\alpha q/J+\gamma q/I}.
\]
The first expression is nondecreasing in $m$ because $mI,mJ$ increase. The second is nondecreasing in $u$ because $q,q/J$ decrease and $I$ is constant in $u$. Hence it suffices to check $m=(c-1)/f$, $u=1$. Only scalar inequalities are compared here. The endpoint data need not come from a physical box. Rename $1+D$ as $C$. Then
\[
 0<d\le e,\qquad 1<B<de,\qquad b+c-B-1<C<1+bc/(1+B).
\]

\subsection{A finite sign certificate for both upper bounds}\label{app:guards}
At these endpoint gains $r=1$, $\rho=(bI+BJ)/(I+J)$ and $X=fIJ/(I+J)$. For either $U=U_R,U_L$ and fixed $y$, multiply $S(0)-(T-1)[U(\rho,y)-X]$ by $I+J$. The result is
\[
 \Psi=TfIJ+D_0(bI+BJ)-(T-1)[I U(b,y)+J U(B,y)].
\]
Positivity gives $L_*D_*<1$ by compactness when $T>1$, and when $T\le1$ the product is zero. Parametrize by $x,y,v,w\ge0$ (here $y$ is a shape variable). Use $d=1+x$, $e=d+y$ for $d\ge1$, or $d=1/(1+x)$, $e=(1+x)(1+y)$ for $d\le1$. Then
\[
 B=\frac{1+vde}{1+v},\quad b=B+1+d,\quad c=B+1+e,\quad
 C=\frac{b+c-1-B+w[1+bc/(1+B)]}{1+w}.
\]
Strict enlargement at the start ensures that the two interpolation parameters are finite. The reciprocal frequency intervals do include both endpoints.

For reproducibility let $A_0=1+v$ or $(1+v)(1+x)$, respectively. Put hats on $B,b,c$ to denote multiplication by $A_0$, and let $\ell=(1+w)(A_0+\hat B)$, $\hat C=A_0\ell C$. Define
\begin{align*}
 n&=\hat b-A_0,\quad k=\hat c-\hat B,\quad h=\hat c-A_0,\quad f_0=\hat b-\hat B,\\
 D&=\hat C-\ell A_0,\quad E=\hat C-\ell\hat B,\quad R=\ell nkh^2,\\
 i&=k[\ell(2\hat b\hat c-A_0(\hat b+\hat c))-D(\hat B-A_0)],\\
 j&=n[Eh+Dk-\ell\hat c(\hat c-\hat b)].
\end{align*}
Then $I=A_0i/R$, $J=A_0j/R$, $T=\ell^2h\hat B\hat b^2/T_d$, $T_d=A_0 f_0 DE$. Set $z=(b-1)y_R$ or $(c-B)y_L$ for the two reciprocal frequencies and $q_0=n$ or $k$, respectively. Write $R^2q_0T_d\Psi=Z_0+Z_1z+Z_2z^2$. The three coefficients in the basis $(1-z)^2,z(1-z),z^2$ are $Z_0,2Z_0+Z_1,Z_0+Z_1+Z_2$. The function \texttt{guards} verifies all twelve polynomials, each with a positive constant and no negative coefficient. The counts of nonzero coefficients are 139249 and 182580 for the two charts.

\paragraph{How the integer calculation covers a continuum.}
The class \texttt{Bound} propagates coordinatewise degree bounds and upper bounds on coefficient absolute sums by the triangle inequality and submultiplicativity. Use a mixed-radix index with radices one greater than the degree bounds. It separates every monomial. Substitute powers of a base $2^{8k}$ greater than twice the largest absolute sum. The first negative coefficient, if present, would set the high bit in its own byte block, since smaller nonnegative coefficients could not carry. The verifier checks every block and, for Appendix~\ref{app:guards}, the constant terms. This is an exact expansion. The separate rational substitutions in \texttt{check\_clear.py} test the transcription only.

\FloatBarrier
\section{Proofs of Lemmas~\ref{lem:weak} and~\ref{lem:parity}}\label{app:lemmas}
\emph{Proof of Lemma~\ref{lem:weak}.} Fix $p\in\mathcal P$ and let $g=b/p$. It is proper, analytic in $\re s\ge0$, continuous there including the point at infinity, and has nonnegative real part on the imaginary axis. By the minimum principle, $\re g\ge0$ in the closed right half-plane, and $\re g>0$ in the open half-plane unless $\re g\equiv0$; the latter would make $g$ an imaginary constant, hence zero because $g$ is real on the real axis, contradicting $b\ne0$. So $g$ has no zero in the open half-plane and is positive on the positive real axis; hence the leading coefficient of $b$ is positive.

Consider a zero of $g$ on the boundary, at $s=i\omega_0$ or at $s=\infty$, and let $z$ be a local coordinate that points into the half-plane ($z=s-i\omega_0$, or $z=1/s$ at infinity), so that $g=az^k(1+o(1))$ with $a\ne0$, $k\ge1$, on $\re z>0$. If $k\ge2$, or if $k=1$ and $a$ is not a positive real number, there is an angle $\theta_0$ with $|\theta_0|<\pi/2$ and $\re(ae^{ik\theta_0})<0$; then $\re g(re^{i\theta_0})=r^k\bigl(\re(ae^{ik\theta_0})+o(1)\bigr)<0$ for small $r>0$, which contradicts $\re g\ge0$. Hence $k=1$ and $a>0$: boundary zeros are simple and have a positive derivative in the inward direction. At infinity this says that $b_n=0$ implies $b_{n-1}/a_n>0$, so $\deg b\ge n-1$. At a zero $i\omega_0$ with $\omega_0\ne0$ it says $b'(i\omega_0)/p(i\omega_0)>0$ for every $p\in\mathcal P$, which would force all the values $p(i\omega_0)=E_p(\omega_0^2)+i\omega_0O_p(\omega_0^2)$ onto one ray. This is impossible, because the box has a nondegenerate interval in each parity and $\omega_0\ne0$, so these values fill a rectangle with nonempty interior. Thus $b$ has no zero on the imaginary axis except possibly a simple one at the origin, and (a) follows: $b$ is $b_{\deg b}>0$ times a monic Hurwitz polynomial, possibly times $s$, and $\deg b\ge n-1\ge1$.

(b) A common root $t_1\ne0$ of $E_b$ and $O_b$ would give the pair of zeros $\pm i\sqrt{t_1}$ of $b(s)=E_b(-s^2)+sO_b(-s^2)$, symmetric about the origin, which (a) excludes; a common root $t_1=0$ would give a double zero of $b$ at the origin. \hfill\qedsymbol

\emph{Proof of Lemma~\ref{lem:parity}.} Suppose the odd part $O$ is common to all members; fix $p_\circ\in\mathcal P$ and put $O_b=O$, $E_b=\epsilon E_{p_\circ}$, so that $H_p=\epsilon E_pE_{p_\circ}+tO^2$. At $t=0$ and at each positive root $r$ of $O$ the number $E_p(r)=p(i\sqrt r)$ is nonzero for every $p\in\mathcal P$, hence of constant sign on the connected set $\mathcal P$, and $E_pE_{p_\circ}>0$ there, uniformly by compactness. The leading coefficients of all $E_p$ have the same sign, so $E_pE_{p_\circ}>0$ for $t\ge t_\star$, uniformly, for some $t_\star>0$. On $[0,t_\star]$ the product is uniformly positive on neighborhoods of $0$ and of the roots of $O$, and outside them $tO^2$ has a positive lower bound. A small $\epsilon>0$ therefore gives $H_p>0$ on $[0,\infty)$, and $b$ has exact degree $n$ with $b_n>0$. If the even part is common, take $E_b=E$ and $O_b=\epsilon O_{p_\circ}$ and argue in the same way at the positive roots of $E$. \hfill\qedsymbol

\section{A monic polytope with equivalent tests}\label{app:polytope}
We use the notation of Section~\ref{sec:polytope}.
\begin{proposition}[A monic polytope for the two tests]\label{prop:polytope}
Let $\mathcal P$ be a box of order $n$ with Kharitonov polynomials $k_0,\dots,k_3$, let $\hat k_i$ be $k_i$ divided by its leading coefficient, and let $\mathcal Q=\operatorname{conv}\{\hat k_0,\dots,\hat k_3\}$, a polytope of monic polynomials.
\begin{enumerate}
\item Every member of $\mathcal Q$ is a positive multiple of a member of $\mathcal P$. Hence $\mathcal P$ is robustly Hurwitz if and only if every member of $\mathcal Q$ is Hurwitz.
\item For a real polynomial $b$ of degree at most $n$ and $t\ge0$, $H_p(t;b)>0$ for all $p\in\mathcal P$ if and only if $H_q(t;b)>0$ for all $q\in\mathcal Q$; the same holds with $\ge$.
\end{enumerate}
Consequently $\mathcal P$ and $\mathcal Q$ have the same strict numerators and the same weak numerators, and $G_n$ is equivalent to the statement that every polytope $\mathcal Q$ which arises in this way from a robustly Hurwitz box of order $n$ has a common SPR numerator of degree $n$.
\end{proposition}
\begin{proof}
(1) Let $\alpha_i>0$ be the leading coefficient of $k_i$ and $\lambda_i\ge0$, $\sum_i\lambda_i=1$. Then $\sum_i\lambda_i\hat k_i=\Lambda\sum_i\mu_ik_i$ with $\Lambda=\sum_j\lambda_j/\alpha_j>0$ and $\mu_i=\lambda_i/(\alpha_i\Lambda)$, and $\sum_i\mu_ik_i$ is a convex combination of members of the convex set $\mathcal P$. If $\mathcal P$ is robustly Hurwitz, so is $\mathcal Q$; conversely $\mathcal Q$ contains the $\hat k_i$, and Kharitonov's theorem applies. (2) By Lemma~\ref{lem:vertex}, positivity on $\mathcal P$ is positivity at the $k_i$, which is positivity at the $\hat k_i$ because the pairing is homogeneous in $p$, which is positivity on $\mathcal Q$ because the pairing is affine in $p$.
\end{proof}
\emph{The normalized image.} Let $\mathcal V$ be the set of all endpoint choices and $\mathcal B$ denote the box in \eqref{eq:enclosure}. Then
\[
 \mathcal Q\subseteq\mathcal N
 =\operatorname{conv}\{v/v_n:v\in\mathcal V\}\subseteq\mathcal B .
\]
Indeed, if $p=\sum_v\lambda_v v$ is a convex combination, then $p/a_n$ uses weights $\lambda_v v_n/a_n$ on $v/v_n$. Conversely, divide the normalized weights by $v_n$ and renormalize their sum to one. If the leading coefficient is fixed, $\mathcal N=\mathcal P/u_n$, but the first inclusion can still be strict. For example, take a monic cubic with $a_0\in[1,2]$ and $a_1,a_2\in[2,3]$. It is robustly Hurwitz since $a_2a_1\ge4>2\ge a_0$. Every Kharitonov polynomial satisfies $a_0+a_2=4$, whereas $(a_0,a_1,a_2)=(1,2,2)$ does not. The exact monic image of a box is described in \cite[Proposition~C.1]{sharp}.

\emph{Dimension of the test polytope.} Suppose $n\ge2$, the box is robustly Hurwitz and both parities vary. The four columns $k_0,k_1,k_2,k_3$ are $v,v+y,v+x,v+x+y$, with $x,y$ nonzero and supported on even and odd indices, respectively. The even part of $v$ cannot be proportional to $x$ since $v_0,v_2>0$ and $x_0x_2\le0$. Thus $v,x,y$ are independent. Normalizing the columns preserves rank three, so the monic points have affine dimension two. Their unique dependence up to scaling is
\[
 \alpha_0\hat k_0+\alpha_3\hat k_3
 =\alpha_1\hat k_1+\alpha_2\hat k_2 .
\]
The sums of the positive coefficients agree by the leading coordinate. The diagonals $03$ and $12$ therefore meet in their relative interiors. No three points are collinear, since all four coefficients in the unique relation are nonzero. Hence $\mathcal Q$ is a planar convex quadrilateral. If one parity is fixed, the hull reduces to a segment or a point.

\emph{Relation to the segment theorem.} Each of the pairwise segments joining two of the $\hat k_i$ lies in $\mathcal Q$ and is Hurwitz, so by \cite[Theorem~1]{ywa} every \emph{pair} of normalized vertices of a robustly Hurwitz box has a common SPR numerator, at every order. That theorem gives nothing for three or four vertices, because the numerators of different pairs need not coincide; $G_n$ asks for one numerator of all four. At order nine this fails although every three of the four vertices still have a common numerator (Proposition~\ref{prop:anatomy}).

\FloatBarrier
\section{Data for the ninth-order theorem}\label{app:nonic}
\emph{The feasible numerator.} Table~\ref{tab:feasible} gives the common SPR numerator $b^{(1)}$ of Theorem~\ref{thm:nonic}, item~2. Its coefficients are exact decimals and must be used as printed (Remark~\ref{rem:thin}).
\begin{table}[H]\centering\footnotesize
\caption{The common SPR numerator $b^{(1)}$ of $\mathcal P(c)$, $1\le c\le\cminus$ (Theorem~\ref{thm:nonic}, item~2), in ascending order of coefficients. All decimals are exact.}\label{tab:feasible}
\begin{tabular}{rl}\toprule $j$&$b^{(1)}_j$\\\midrule
\TableSharpFeasibleRows
\bottomrule\end{tabular}\end{table}

\emph{How the data were found (not used in any proof).} The ten tests $i\ne2$ and the numerator $b^{(1)}$ come from an exchange iteration for a linear program. For fixed $c$ and fixed $b_8$, the inequalities $H_p(t;b)\ge\delta\,s_p(t)$ for the four Kharitonov polynomials and all $t>0$, with a fixed positive scale $s_p(t)$, define the feasible set of a semi-infinite linear program in $(b,\delta)$. Maximizing $\delta$ by a single-exchange iteration with ten active tests, in $110$-digit floating-point arithmetic, gives an optimal margin $\delta(c)$ that decreases through zero at $c\approx9.1253157427$, with ten positive dual weights; this is the estimate of $c_*$ quoted in Remark~\ref{rem:thin}, and neither it nor the search is used in a proof. The numerator $b^{(1)}$ is the optimal one at $c_-$, rounded to $36$ digits; the tests $i\ne2$ of Table~\ref{tab:tests} are the ten active tests at $c_+$, rounded to $16$ digits; test~2 was added to obtain a certificate by finite tests alone.

\emph{Two numerators that cover $\mathcal P(10^6)$ (Proposition~\ref{prop:anatomy}, item~1).} The polynomial $b^L$ of Table~\ref{tab:cover} is a common SPR numerator of the sub-box $10^{-6}\le a_9/u_9\le1/5$, and $b^H$ of the sub-box $199999/10^6\le a_9/u_9\le1$. The Sturm variation counts $(V(0^+),V(+\infty))$ of the eight pairings are $(2,2),(3,3),(4,4),(3,3)$ for $b^L$ and $(2,2),(3,3),(4,4),(2,2)$ for $b^H$, in the vertex order $0,1,2,3$; equal counts mean no root in $(0,\infty)$.
\begin{table}[H]\centering\footnotesize
\caption{Two numerators covering $\mathcal P(10^6)$, in ascending order of coefficients}\label{tab:cover}
\begin{tabular}{rll}\toprule $j$&$b^L_j$&$b^H_j$\\\midrule
\TableCoverRows
\bottomrule\end{tabular}\end{table}

\emph{Three vertices (Proposition~\ref{prop:anatomy}, item~2).} The eight numerators, four for $\mathcal P(c_+)$ and four for $\mathcal P(10^6)$, have rational coefficients of up to $60$ significant digits and are listed in the ancillary data only. They were found by a cutting-plane search in high-precision decimal arithmetic and are verified by Sturm sequences in exact arithmetic.

\emph{All polynomial numerators (Proposition~\ref{prop:anydegree}).} Besides the identity \eqref{eq:anydegree}, the ancillary data contain, for $\mathcal P(c_+)$ and for $\mathcal P(10^6)$, an independently found certificate of twelve rows in $\RR^{11}$, eleven tests and the row of the sign condition $b_{10}\ge0$, of rank eleven with a positive dependence, and the two polynomials of degree ten with $b_{10}<0$ mentioned after the proposition.

\emph{Normalized enclosure (Remark~\ref{rem:cover}).} Divide each of the four Kharitonov polynomials of $\mathcal P(10^6)$ by its leading coefficient, and take coefficientwise minima and maxima to obtain the smallest monic box containing them. The signs of the nine leading principal Hurwitz minors of its four Kharitonov polynomials are
\[
\begin{array}{c|c@{\quad}c|c}
0&\texttt{++{-}{-}{-}{-}+++}&1&\texttt{+++{-}{-}{-}{-}++}\\
2&\texttt{+{-}{-}{-}{-}++++}&3&\texttt{+++++{-}{-}{-}{-}}
\end{array}
\]
so none of them is Hurwitz.

\FloatBarrier
\section{Programs}\label{app:repro}
All programs use exact rational or integer arithmetic for the statements proved. Paths are relative to \path{anc/}. Run Python 3.12 with assertions enabled.
\begin{center}\small
\begin{tabular}{@{}p{0.50\linewidth}p{0.44\linewidth}@{}}\toprule
Statement&Program\\\midrule
Appendix~\ref{S:bounds}, 28 sign polynomials&\path{sextic/GSPR6_signs.py}\\
Appendix~\ref{S:bounds}, transcription test&\path{sextic/check_clear.py}\\
Section~\ref{sec:six}, worked example&\path{sextic/worked.py}\\
Theorem~\ref{thm:nonic}, items 1--3, from the printed tables&\path{nonic/verify_g9.py}\\
Theorem~\ref{thm:nonic}, items 2 and 3, from the data files&\path{nonic/r10_sharp_independent.py}\\
Proposition~\ref{prop:anatomy}, item 1, and Remark~\ref{rem:cover}&\path{nonic/verify_paper.py}\\
Proposition~\ref{prop:anatomy}, item 2&\path{nonic/r11_triples.py}\\
Proposition~\ref{prop:anydegree}&\path{nonic/r11_anydegree.py}\\
Remark~\ref{rem:eleven}&\path{nonic/r10_sharp.py}\\
Remark~\ref{rem:thin}&\path{nonic/r11_thin_margin.py}\\\bottomrule
\end{tabular}\end{center}

\FloatBarrier
\end{document}